\pdfoutput=1
\documentclass[preprint,11pt,nopreprintline]{elsarticle}
\usepackage[a4paper,margin=2.5cm]{geometry}
\usepackage[T1]{fontenc}
\usepackage{lmodern}
\usepackage{textcomp}
\usepackage{amsmath,amssymb}
\usepackage{bm}
\usepackage{upgreek}
\usepackage{booktabs}
\usepackage{array}
\usepackage{graphicx}
\usepackage{url}
\usepackage{xurl}
\usepackage{xcolor}
\usepackage[colorlinks=true,allcolors=blue]{hyperref}

\begin{document}

\begin{frontmatter}

\title{A Three-Dimensional Level-Set Framework for Stress-Coupled Thermal
Oxidation of Silicon}

\author[iue]{Lado Filipovic\corref{cor1}}
\ead{filipovic@iue.tuwien.ac.at}
\cortext[cor1]{Corresponding author.}
\affiliation[iue]{organization={CDL for Multi-Scale Process Modeling of
  Semiconductor Devices and Sensors, Institute for Microelectronics, TU Wien},
  addressline={Gu\ss{}hausstra\ss{}e 27-29},
  postcode={1040},
  city={Vienna},
  country={Austria}}

\begin{abstract}
We present a model of stress-coupled thermal oxidation of silicon in the
open-source process simulator ViennaPS. Oxidant diffusion and mechanics are
solved in 2-D and 3-D on a Cartesian level-set grid without a volume mesh. The
oxide is modelled as a
Maxwell fluid with Eyring viscosity, coupled to a Si$_3$N$_4$ mask or a
permeable film in one mechanics system, and its compression lowers the
reaction rate and diffusivity. The diffusion, oxide flow, mask mechanics,
and stress laws are verified against exact solutions, and the stress laws are
calibrated on measurements of wet and dry oxidation of silicon cylinders and holes
at 800\,\textdegree C to 1200\,\textdegree C. With the same parameters, the computed
Si/SiO$_2$ interface agrees better with two measured cross-sections of local
oxidation of silicon (LOCOS) than that of a published LOCOS-calibrated model.
For LOCOS with a permeable atomic-layer-deposited Al$_2$O$_3$ mask that lifts
and bends as the oxide grows, the model reproduces the
measured oxide thickness under and beside the mask with rate constants and
permeability set for the experiment. In 3-D, the oxide grows
thicker under the corner of a nitride island than under its straight edges,
and compressed field oxide in narrow windows grows thinner than planar
oxide. Adaptive time stepping reduces the number of steps by a factor of
1.6 to 4.8 with nearly identical results. On a desktop GPU, a 3-D
simulation runs up to 1.8 times faster than on eight cores of a cluster node,
with the same time steps and interfaces.
\end{abstract}


\end{frontmatter}

\section{Introduction}
\label{sec:intro}

Thermal oxidation converts silicon into silicon dioxide and is one of the
critical steps of silicon device fabrication. In the local oxidation of silicon
(LOCOS), the oxide grows in the openings of a Si$_3$N$_4$ mask. LOCOS
isolates neighbouring devices in integrated circuits~\cite{Kao1987} and is
also used to form optical waveguides for photonic circuits~\cite{Drob2025}.
Under such a mask and on nonplanar structures, the oxide grows nonuniformly,
more slowly at the corners of silicon trenches and on strongly curved silicon
surfaces~\cite{Kao1987}. At the edge of a LOCOS mask, it extends under the
mask in a tapered wedge known as the bird's
beak~\cite{Chin1983}. These shapes matter in trench and LOCOS isolation and
in the trench capacitors of memory cells, and they affect the breakdown
voltage and the leakage current of the devices~\cite{Kao1987}.

The oxidant, O$_2$ or H$_2$O, diffuses from the ambient through the oxide and
reacts with silicon at the Si/SiO$_2$ interface. On a planar wafer, these two
steps give the linear-parabolic growth law of Deal and
Grove~\cite{DealGrove1965}, and in dry oxygen, thin oxides grow faster than
this law predicts~\cite{Massoud1985}. Each volume of consumed silicon
becomes 2.27 volumes of oxide, so on a planar wafer, the new oxide lifts the
oxide above it. On curved surfaces and under a mask, the oxide has to
deform to make room for the new oxide, and the mask bends. Kao et al.\ measured the oxide
grown on silicon cylinders of controlled radius and found the oxidation
retarded at low temperature and small radius, more on concave than on convex
surfaces~\cite{Kao1987}. They identified the viscous stress from the
nonuniform deformation of the oxide as the cause of the
retardation~\cite{Kao1988}. In their model, the stress normal to the interface
lowers the reaction rate on both kinds of surface, and the stress in the
oxide bulk, compressive on concave and tensile on convex surfaces, accounts
for the thinner oxide on concave surfaces. The oxide shape therefore follows
from oxidant diffusion, the flow of oxide and mask, and stress-dependent
kinetics, solved together while the interfaces move, and at the corners of
mask openings and of trenches, this coupled problem is three-dimensional. The
measured
oxide profiles available for comparison, however, are 2-D cross-sections of
silicon cylinders~\cite{Kao1987} and of LOCOS structures with
nitride~\cite{Senez2000} and Al$_2$O$_3$~\cite{Drob2025} masks, so a 3-D
model has to be calibrated
and validated in 1-D and 2-D.

Two-dimensional models of this coupled problem were developed in the 1980s
and 1990s. Chin et al.~\cite{Chin1983} solved the oxidant diffusion together
with an incompressible viscous flow of the oxide, with the nitride mask as an
elastic beam and with stress-independent kinetics. Matsumoto and
Fukuma~\cite{Matsumoto1985} described oxide and nitride as viscoelastic
Maxwell materials and attributed the remaining differences from measured
LOCOS profiles to a reaction rate retarded by compressive stress. Sutardja
and Oldham~\cite{Sutardja1989} fitted a stress-dependent diffusivity,
reaction rate, and viscosity to the cylinder data, and Rafferty et
al.~\cite{Rafferty1989plastic,Rafferty1989cylinder} showed that plastic flow
of the oxide, described by an Eyring viscosity, keeps the stress far below
the estimates of linear viscous flow. Senez et
al.~\cite{Senez1994,Senez1996} combined a viscoelastic oxide and nitride with
diffusivity and reaction-rate laws that act only under compression,
calibrated on the cylinders and on LOCOS structures. Senez, Hoffmann, and
Tixier~\cite{Senez2000} later calibrated a viscoelastic model on measured
cross-sections of recessed LOCOS structures by response-surface methodology.

\begin{figure}[!htbp]
  \centering
  \includegraphics[width=\textwidth]{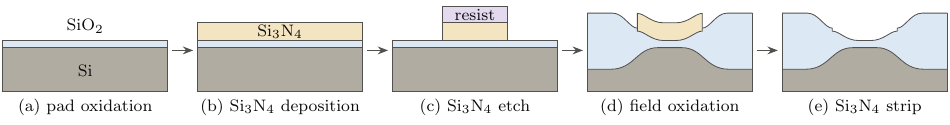}
  \caption{Steps of a LOCOS module, with the structure after each step (not to
  scale).}
  \label{fig:flow}
\end{figure}

Oxidation is one step of a process flow, between the etching and deposition
steps that shape the device topography, as in the LOCOS module of
Fig.~\ref{fig:flow}. In this module, a pad oxide is grown on the bare wafer,
and a Si$_3$N$_4$
layer deposited on it is patterned by lithography and plasma etching. The
field oxide then grows in the openings of the nitride, and the nitride is
removed. Topography simulators such as
ViennaPS~\cite{Reiter2025,ViennaPS} compute such a sequence of steps on one
representation of the structure, in which each material surface is the zero
level set of a function on a Cartesian grid~\cite{Osher1988}.
Hollauer et al.~\cite{Hollauer2003,Hollauer2005} solved the oxidation step
itself in 3-D with finite elements on tetrahedral meshes, with the Si/SiO$_2$
interface spread into a
reaction layer of finite width. Unstructured meshes of this kind have to be
generated for the 3-D structure and regenerated as the material interfaces
move. Suvorov et al.~\cite{Suvorov2006} avoided this mesh generation in
Silvaco's commercial simulator Victory Process by solving the oxidation with
level sets on fixed Cartesian grids with adaptive mesh refinement. On the
level-set grid, the oxidation uses the same representation of the structure
as the etching and deposition steps.

Commercial process simulators such as TSUPREM-4 and Sentaurus Process
contain stress-dependent oxidation models, and their source code is
proprietary. The 2-D process simulator SUPREM-IV.GS~\cite{Suprem4} solves a
viscous oxide and nitride with stress-dependent viscosity, reaction rate, and
diffusivity. Its source is free for non-commercial use, and the code is no
longer developed. FLOOPS~\cite{FLOOPS} is distributed on
request through a license form, and the open-source
GSS-TechSim~\cite{GSS} grows the oxide by the Deal-Grove law with an
analytical bird's beak. No maintained open-source code couples oxidant
diffusion, viscoelastic oxide flow, mask mechanics, and stress-dependent
kinetics, and none solves the oxidation in 3-D on the grid of a topography
simulator.

This paper presents an open-source model of stress-coupled thermal oxidation
in ViennaPS, with its solvers in the level-set library
ViennaLS~\cite{ViennaLS}. Oxidant diffusion and the
mechanics of oxide and mask are solved in 2-D and 3-D on the Cartesian grid
of the level sets without a volume mesh. The oxide is modelled as an
incompressible Maxwell fluid with an Eyring viscosity, which decreases with
the shear stress. A
Si$_3$N$_4$ mask is modelled as a compressible Maxwell body and a permeable
barrier film as an elastic layer, and either is solved together with the
oxide in one mechanics system. The stress of this system acts back on the
oxidation, since compressive stress normal to the Si/SiO$_2$ interface lowers
the reaction rate and compressive pressure lowers the oxidant diffusivity. The
coupled problem is solved from a given oxide or from bare silicon, on which a
native oxide grows by the one-dimensional law until the grid resolves it. The
time step then follows the computed interface speeds, the grid can be
coarsened once as the oxide thickens, and the diffusion and the 3-D mechanics
can be solved on a graphics processing unit (GPU).

The oxidant diffusion, the oxide flow, the mask mechanics, and the stress laws
are verified against exact solutions, and planar runs reproduce the growth
laws of
Deal and Grove~\cite{DealGrove1965} and of Massoud et al.~\cite{Massoud1985}.
The stress laws are calibrated on the oxidized cylinders of Kao et
al.~\cite{Kao1987}. With no parameter calibrated on LOCOS, the computed Si/SiO$_2$ interface
agrees better with two measured LOCOS cross-sections of Senez et
al.~\cite{Senez2000} than the interface of their LOCOS-calibrated model, so
the same stress laws describe both experiments.
The model is also applied to LOCOS with an ultrathin
Al$_2$O$_3$ film grown by atomic layer deposition, which Drob et al.\ proposed
as an oxidation barrier in place of a silicon nitride mask several hundred
nanometres thick~\cite{Drob2025}. The oxidant diffuses through this film, so
that oxide also grows under it, and the film lifts and bends as the oxide grows.
Finally, the oxide shape and stress of a
LOCOS structure are computed in 3-D at the corner of a nitride mask. On a
desktop PC with one GPU, this simulation runs up to 1.8 times faster than on
eight cores of a cluster node, with the same result.

Section~\ref{sec:model} describes the physical model and
Section~\ref{sec:numerics} its numerical implementation on the level-set
grid, with solvers for CPU and GPU. Section~\ref{sec:vv} contains the
verification and validation of the model and its applications, and
Section~\ref{sec:performance} reports the adaptive time step, the GPU
speedup, and the grid convergence. Section~\ref{sec:discussion} discusses the
physics of the results and compares the model with earlier work, and
Section~\ref{sec:conclusion} concludes.

\section{Physical model}
\label{sec:model}

\begin{figure}[!htbp]
  \centering
  \includegraphics[width=\textwidth]{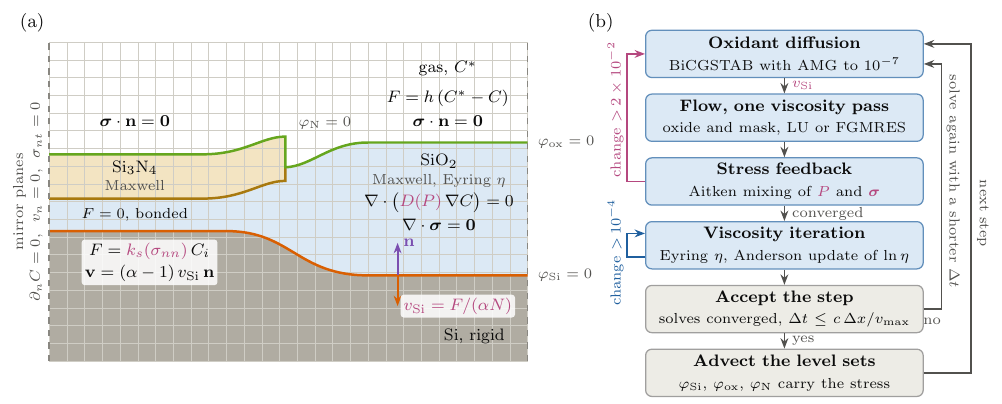}
  \caption{Model and time step. (a) LOCOS cross-section between two mirror
  planes on the Cartesian grid of the level sets (not to scale), with the
  materials, equations, and boundary conditions of
  Section~\ref{sec:kinetics} to Section~\ref{sec:mask} and the couplings of
  diffusion and mechanics in magenta. (b) Flow chart of one time step with
  its iteration loops (Section~\ref{sec:coupling} and
Section~\ref{sec:diffsolver} to Section~\ref{sec:timestep}).}
  \label{fig:schematic}
\end{figure}

The model describes a silicon substrate, the oxide on it, an optional mask,
and the gas above them, in two or three dimensions
(Fig.~\ref{fig:schematic}a), with the silicon modelled as rigid. Oxidant from
the gas
diffuses through the oxide and reacts with the silicon at the Si/SiO$_2$
interface. The new oxide expands and drives the flow of the oxide and the
deformation of the mask, and the stress of this flow changes the reaction
rate and the oxidant diffusivity. These processes are solved together in each
time step, and the interfaces then move with the computed velocities
(Fig.~\ref{fig:schematic}b). Section~\ref{sec:kinetics} to
Section~\ref{sec:mask} give the equations for the oxidant, the oxide, and the
mask,
Section~\ref{sec:levelset} the representation and motion of the interfaces,
and Section~\ref{sec:coupling} the coupling within a time step.
Table~\ref{tab:params} lists the parameters of these equations.

\begin{table}[!htbp]
  \centering
  \caption{Parameters of the oxidation model. The rate constants
  follow $c\,\exp(-E/k_\mathrm{B}T)$ and are given as $c$ and $E$.}
  \label{tab:params}
  \small
  \begin{tabular}{@{}llll@{}}
    \toprule
    Quantity & Symbol & Value & Source\\
    \midrule
    Volume ratio of oxide to consumed silicon & $\alpha$ & 2.27 & \cite{Senez1996}\\
    Gas transfer coefficient & $h$ & 100\,$\upmu$m/h &
      $h \gg k_\mathrm{s}$~\cite{DealGrove1965}\\
    Parabolic rate constant, wet & $B$ &
      386\,$\upmu$m$^2$/h, 0.78\,eV & \cite{Deal1978}\\
    Linear rate constant, wet & $B/A$ &
      $9.70\times10^{7}$\,$\upmu$m/h, 2.05\,eV & \cite{Deal1978}\\
    Parabolic rate constant, dry & $B$ &
      772\,$\upmu$m$^2$/h, 1.23\,eV & \cite{Ho1983}\\
    Linear rate constant, dry & $B/A$ &
      $3.71\times10^{6}$\,$\upmu$m/h, 2.00\,eV & \cite{Ho1983}\\
    Linear rate of (110) relative to (100) & $r$ & 1.45 & \cite{Kao1987}\\
    Reaction activation volume & $V_k$ & 10\,\AA$^3$ &
      Sec.~\ref{sec:kao}\\
    Diffusion activation volume, wet, dry & $V_D$ & 42\,\AA$^3$, 25.5\,\AA$^3$ &
      Sec.~\ref{sec:kao}\\
    Oxide viscosity at 1000\,\textdegree C, wet, dry & $\eta_\mathrm{ref}$ &
      $3.96\times10^{13}$, $1.08\times10^{17}$\,Pa\,s &
      Sec.~\ref{sec:kao}\\
    Activation energy of the oxide viscosity, wet, dry & $E_\eta$ &
      4.66\,eV, 6.73\,eV & Sec.~\ref{sec:kao}\\
    Shear activation volume of the oxide & $V_\mathrm{c}$ & 300\,\AA$^3$ &
      \cite{Sutardja1989,Senez1996}\\
    Shear modulus of the oxide & $G$ & $3\times10^{10}$\,Pa &
      \cite{Spinner1956}\\
    Width of the conversion zone at the Si front & $\delta$ & 1\,nm &
      \cite{Ourmazd1987,Queeney2000,Muller1999}\\
    Young's modulus and Poisson's ratio of Si$_3$N$_4$ & $E$, $\nu$ &
      270\,GPa, 0.27 & \cite{VelosaMoncada2022}\\
    Si$_3$N$_4$ viscosity, 800\,\textdegree C to 1100\,\textdegree C & $\eta_\mathrm{N}$ &
      $6\times10^{15}$\,Pa\,s to $1\times10^{14}$\,Pa\,s & \cite{Senez1996}\\
    Si$_3$N$_4$ shear activation volume, 800\,\textdegree C to 1100\,\textdegree C &
      $V_\mathrm{N}$ & 120\,\AA$^3$ to 350\,\AA$^3$ & \cite{Senez1996}\\
    \bottomrule
  \end{tabular}
\end{table}

\subsection{Oxidant diffusion and kinetics}
\label{sec:kinetics}

The oxidant crosses the oxide much faster than the interfaces move, so its
concentration $C$ obeys the steady diffusion equation
\begin{equation}
  \nabla\cdot(D\,\nabla C) = 0
  \label{eq:diffusion}
\end{equation}
in the oxide, with the diffusivity $D$. With the outward unit normal
$\mathbf{n}_\mathrm{o}$ of the oxide, the boundary conditions are
\begin{alignat}{2}
  -D\,\nabla C\cdot\mathbf{n}_\mathrm{o} &= h\,(C - C^*) &\qquad&
    \text{at the surface to the gas,} \label{eq:bcgas}\\
  -D\,\nabla C\cdot\mathbf{n}_\mathrm{o} &= k_\mathrm{s}\,C &&
    \text{at the Si/SiO$_2$ interface,} \label{eq:bcreaction}\\
  \nabla C\cdot\mathbf{n}_\mathrm{o} &= 0 &&
    \text{at a Si$_3$N$_4$ mask and at mirror planes,} \label{eq:bczero}
\end{alignat}
where $h$ is the gas transfer coefficient, $C^*$ the concentration in
equilibrium with the gas, and $k_\mathrm{s}$ the reaction rate. Every reacting
oxidant molecule becomes part of the oxide, which holds $N$ oxidant molecules
per unit volume, so the oxide volume grows by $k_\mathrm{s} C_\mathrm{i}/N$
per unit time and unit interface area, where $C_\mathrm{i}$ is the
concentration at the interface. The oxide occupies $\alpha = 2.27$ times the
volume of the silicon it consumes, the inverse of the silicon-to-oxide
conversion factor 0.44 of Senez et al.~\cite{Senez1996}. The Si front
therefore recedes with the
speed
\begin{equation}
  v_\mathrm{Si} = \frac{k_\mathrm{s}\,C_\mathrm{i}}{\alpha N},
  \label{eq:vsi}
\end{equation}
and the new oxide leaves the front with the velocity
$(\alpha - 1)\,v_\mathrm{Si}\,\mathbf{n}$, where $\mathbf{n}$ is the front
normal pointing into the oxide. For a planar oxide of thickness $X$,
Eq.~\eqref{eq:diffusion} to Eq.~\eqref{eq:vsi} give the linear-parabolic law of
Deal and Grove~\cite{DealGrove1965},
\begin{equation}
  \frac{\mathrm{d}X}{\mathrm{d}t}
  = \frac{C^*/N}{1/k_\mathrm{s} + X/D + 1/h}
  = \frac{B}{A + 2X}, \qquad
  B = \frac{2DC^*}{N}, \qquad
  A = 2D\left(\frac{1}{k_\mathrm{s}} + \frac{1}{h}\right).
  \label{eq:dealgrove}
\end{equation}

The model uses $C^* = N = 1$, $D = B/2$, and $k_\mathrm{s} = B/A$, with the
parabolic and linear rate constants $B$ and $B/A$
(Section~\ref{S-app:dealgrove} of the supplementary material). The gas
transfer coefficient only has to be large compared with $k_\mathrm{s}$, since
Deal and Grove found that gas-phase transport has little influence on the
oxidation rate~\cite{DealGrove1965}. The rate constants $B$ and $B/A$ follow
Arrhenius laws (Table~\ref{tab:params}), for wet oxidation from the
measurements of Deal in pyrogenic steam~\cite{Deal1978} and for dry oxidation
from the SUPREM-III model~\cite{Ho1983}. The linear rate of (100) silicon
is that of (111) silicon divided by 1.68~\cite{Deal1978,Ho1983}. Along a
curved front, the
linear rate follows the orientation of the front,
\begin{equation}
  k_\mathrm{s}(\mathbf{n}) = k_\mathrm{s}^{(100)}
  \left[1 + (r - 1)\left(1 - (\mathbf{n}\cdot\mathbf{a})^2\right)\right],
  \label{eq:orientation}
\end{equation}
where $\mathbf{a}$ is the wafer normal and $r = 1.45$ the ratio of the linear
rate on the faces perpendicular to a (100) wafer to that on the wafer surface.
These faces are modelled as (110) faces. Kao et al.\ fitted this ratio with
the
Deal-Grove model to wet oxides grown on (110) and (100) trench
sidewalls~\cite{Kao1987}, and it is used here for dry oxidation as well.

In dry oxygen, thin oxides grow faster than Eq.~\eqref{eq:dealgrove}
predicts. Massoud et al.\ described this growth by
\begin{equation}
  \frac{\mathrm{d}X}{\mathrm{d}t} = \frac{B}{A + 2X}
  + C_1\,e^{-X/L_1} + C_2\,e^{-X/L_2},
  \label{eq:massoud}
\end{equation}
with constants for (100), (110), and (111) silicon at 800\,\textdegree C to
1000\,\textdegree C~\cite{Massoud1985}. This term can be added as a factor on
the reaction rate,
\begin{equation}
  k_\mathrm{s}' = \frac{k_\mathrm{s}\,Q}{1 - Q\,\varepsilon}, \qquad
  Q = \frac{1}{1 + \varepsilon}
      + \frac{C_1 e^{-X/L_1} + C_2 e^{-X/L_2}}{B/A}, \qquad
  \varepsilon = k_\mathrm{s}\left(\frac{X}{D} + \frac{1}{h}\right),
  \label{eq:thinfactor}
\end{equation}
evaluated at the local oxide thickness $X$, the distance from the Si front
to the outer boundary of the oxide. With this factor, a planar oxide follows
Eq.~\eqref{eq:massoud} exactly, and since the extra growth consumes oxidant
like the rest, it vanishes where no oxidant arrives.

Following Kao et al.~\cite{Kao1988} and Sutardja and
Oldham~\cite{Sutardja1989}, the reaction rate and the diffusivity are lowered
under compressive stress by
\begin{align}
  k_\mathrm{s} &= k_{\mathrm{s}0}\,
    \min\!\left[1,\ \max\!\left(0.1,\
    e^{\sigma_{nn} V_k/k_\mathrm{B}T}\right)\right],
  \label{eq:klaw}\\
  D &= D_0\,e^{-\max(P,\,0)\,V_D/k_\mathrm{B}T},
  \label{eq:dlaw}
\end{align}
where $k_{\mathrm{s}0}$ and $D_0$ are the stress-free values, $V_k$ and $V_D$
activation volumes, $k_\mathrm{B}$ the Boltzmann constant, and $T$ the
temperature. The reaction law acts on the normal stress
$\sigma_{nn} = \mathbf{n}\cdot\boldsymbol{\sigma}\cdot\mathbf{n}$ of the oxide
on the interface, against which the new oxide expands, and the diffusivity
law acts on the pressure $P$ in the oxide. The normal stress is positive in
tension and the pressure in compression. Under normal tension, the
reaction keeps its stress-free rate, and under compression, the rate falls at
most to one tenth of it. The diffusivity law acts only under compression, as
in the model of Senez et al.~\cite{Senez1996}, and the oxidant solubility
$C^*$ is modelled as independent of stress. The activation volumes, one $V_k$
for both oxidants and one $V_D$ for each oxidant, are calibrated together with
the oxide viscosity on the oxidized silicon cylinders of Kao
et al.~\cite{Kao1987} in Section~\ref{sec:kao} (Table~\ref{tab:params}).

A permeable mask film, such as the Al$_2$O$_3$ film of
Section~\ref{sec:drob}, is part of the diffusion domain with the diffusivity
$D/\gamma$, where $\gamma$ is the ratio of the oxidant permeability of the
oxide to that of the film. The oxidant diffusion is then solved from the
surface of the film as in Eq.~\eqref{eq:bcgas}, and where the film rests
directly on silicon, the oxidant does not react. A planar film of thickness
$e_\mathrm{c}$ on the
oxide adds the resistance $\gamma e_\mathrm{c}/D$, so the oxide under it
grows by Eq.~\eqref{eq:dealgrove} with $A + 2\gamma e_\mathrm{c}$ in place of
$A$, the relation with which Drob et al.\ described their coated
samples~\cite{Drob2025}.

\subsection{Oxide mechanics}
\label{sec:oxide}

The oxide is modelled as an incompressible Maxwell fluid. Its flow is slow, so inertia
is negligible, and the stress $\boldsymbol{\sigma}$ and the velocity
$\mathbf{v}$ satisfy
\begin{equation}
  \nabla\cdot\boldsymbol{\sigma} = \mathbf{0}, \qquad
  \nabla\cdot\mathbf{v} = 0, \qquad
  \boldsymbol{\sigma} = -P\,\mathbf{I} + \mathbf{s},
  \label{eq:stokes}
\end{equation}
with the pressure $P$ and the deviatoric stress $\mathbf{s}$. The deviatoric
stress follows the Maxwell law
\begin{equation}
  \frac{\mathrm{D}\mathbf{s}}{\mathrm{D}t} + \frac{G}{\eta}\,\mathbf{s}
  = 2G\,\dot{\boldsymbol{\varepsilon}}, \qquad
  \dot{\boldsymbol{\varepsilon}}
  = \tfrac{1}{2}\left(\nabla\mathbf{v} + \nabla\mathbf{v}^\mathsf{T}\right),
  \label{eq:maxwell}
\end{equation}
with the shear modulus $G$, the viscosity $\eta$, and the material derivative
$\mathrm{D}/\mathrm{D}t = \partial/\partial t + \mathbf{v}\cdot\nabla$, so
the stress moves with the oxide and starts from zero in newly formed oxide.
The oxide deforms elastically over times much shorter than its relaxation
time $\eta/G$ and flows like a viscous liquid over much longer times. The
viscosity falls
with the shear stress in the Eyring form of Sutardja and
Oldham~\cite{Sutardja1989},
\begin{equation}
  \eta = \eta_0(T)\,\frac{x}{\sinh x}, \qquad
  x = \frac{\tau V_\mathrm{c}}{2k_\mathrm{B}T}, \qquad
  \tau = \left(\tfrac{1}{2}\,\mathbf{s}:\mathbf{s}\right)^{1/2},
  \label{eq:eyring}
\end{equation}
with the shear activation volume $V_\mathrm{c} = 300$\,\AA$^3$ at all
temperatures. This value lies within the range
of 180\,\AA$^3$ to 1000\,\AA$^3$ of the values that Sutardja and
Oldham~\cite{Sutardja1989} and Senez et al.~\cite{Senez1996} fitted to the
cylinders of Kao et al.\
between 800\,\textdegree C and 1200\,\textdegree C. Below the critical shear stress
$2k_\mathrm{B}T/V_\mathrm{c}$, 0.12\,GPa at 1000\,\textdegree C, the
viscosity stays close to $\eta_0$, and above it, the viscosity drops
exponentially. This plastic flow limits the
stress that the oxide can carry~\cite{Rafferty1989plastic}. The low-stress
viscosity follows the Arrhenius law
\begin{equation}
  \eta_0(T) = \eta_\mathrm{ref}\exp\!\left[\frac{E_\eta}{k_\mathrm{B}}
  \left(\frac{1}{T} - \frac{1}{T_\mathrm{ref}}\right)\right], \qquad
  T_\mathrm{ref} = 1273.15\,\mathrm{K},
  \label{eq:arrhenius}
\end{equation}
where $\eta_\mathrm{ref}$ and $E_\eta$ of wet and of dry oxide are calibrated
together with the activation volumes in Section~\ref{sec:kao}
(Table~\ref{tab:params}). The shear modulus is $G = 3\times10^{10}$\,Pa at all
temperatures, close to the values of 3.2 to $3.4\times10^{10}$\,Pa that
Spinner measured on fused silica between room temperature and
900\,\textdegree C~\cite{Spinner1956}.

At the Si/SiO$_2$ interface, the oxide moves with the expansion velocity,
$\mathbf{v} = (\alpha - 1)\,v_\mathrm{Si}\,\mathbf{n}$, so it neither slips
along the rigid silicon nor separates from it. Surfaces to the gas are free
of traction, $\boldsymbol{\sigma}\cdot\mathbf{n}_\mathrm{o} = \mathbf{0}$,
and at mirror planes, the normal velocity and the shear stress vanish. The
volume
expansion enters the mechanics through the velocity at the Si front, and
stress arises where the oxide cannot flow freely, at curved interfaces and
under a mask. The Si/SiO$_2$ interface is modelled as a conversion zone
of width $\delta = 1$\,nm on the oxide side of the Si
front~\cite{Ourmazd1987,Queeney2000,Muller1999}, in which the new oxide sheds
the in-plane part of its volume expansion~\cite{Ourmazd1987,Kageshima1998} by
flow with the viscosity of Eq.~\eqref{eq:eyring}.

\subsection{Mask mechanics}
\label{sec:mask}

A Si$_3$N$_4$ mask is modelled as a compressible Maxwell body, as in the model
of Senez
et al.~\cite{Senez1996}. Its mean stress
$\sigma_\mathrm{m} = \mathrm{tr}\,\boldsymbol{\sigma}/3$ responds
elastically to a change of volume, and its deviatoric stress relaxes with the
nitride viscosity $\eta_\mathrm{N}$,
\begin{equation}
  \frac{\mathrm{D}\sigma_\mathrm{m}}{\mathrm{D}t} = K\,\nabla\cdot\mathbf{v},
  \qquad
  \frac{\mathrm{D}\mathbf{s}}{\mathrm{D}t}
  + \frac{\mu}{\eta_\mathrm{N}}\,\mathbf{s}
  = 2\mu\,\dot{\boldsymbol{\varepsilon}}', \qquad
  \boldsymbol{\sigma} = \sigma_\mathrm{m}\mathbf{I} + \mathbf{s},
  \label{eq:nitride}
\end{equation}
with the deviatoric strain rate
$\dot{\boldsymbol{\varepsilon}}' = \dot{\boldsymbol{\varepsilon}}
- \tfrac{1}{3}(\nabla\cdot\mathbf{v})\,\mathbf{I}$, the shear modulus
$\mu = E/[2(1+\nu)]$, and the bulk modulus $K = E/[3(1-2\nu)]$. Young's
modulus $E$ and Poisson's ratio $\nu$ are those of LPCVD Si$_3$N$_4$ films
listed by Velosa-Moncada et al.~\cite{VelosaMoncada2022}. The nitride
viscosity follows Eq.~\eqref{eq:eyring} with the activation volume
$V_\mathrm{N}$, and both come from Senez et al.~\cite{Senez1996}, who
tabulated them from 800\,\textdegree C to 1100\,\textdegree C
(Table~\ref{tab:params}). Between the tabulated temperatures, $\ln\eta_\mathrm{N}$
is interpolated linearly in $1/T$ and $V_\mathrm{N}$ linearly in $T$. At
1000\,\textdegree C, the nitride relaxes within
$\eta_\mathrm{N}/\mu \approx 1.3$\,h, comparable to LOCOS oxidation times, so
it bends partly elastically and partly by creep.

Oxide and mask share one velocity field, so velocity and traction are
continuous across their interface and the mask neither slips on the oxide nor
separates from it. Where the mask rests on bare silicon, it is likewise fixed
to the silicon. A mask without viscosity is modelled as a linear elastic body,
with
$\mathrm{D}\boldsymbol{\sigma}/\mathrm{D}t
= \lambda(\nabla\cdot\mathbf{v})\,\mathbf{I}
+ 2\mu\,\dot{\boldsymbol{\varepsilon}}$ and the Lam\'e constant
$\lambda = K - 2\mu/3$. The Al$_2$O$_3$ barrier film of
Section~\ref{sec:drob} is modelled as such an elastic film.

\subsection{Level-set geometry evolution}
\label{sec:levelset}

Each interface is the zero level set of a function on a Cartesian
grid~\cite{Osher1988}, which ViennaLS stores in a sparse hierarchical
run-length encoded data structure~\cite{Ertl2009,ViennaLS}. The functions
$\varphi_\mathrm{Si}$,
$\varphi_\mathrm{ox}$, and $\varphi_\mathrm{N}$ describe the Si/SiO$_2$
interface, the surface of the oxide, and the surface of the mask
(Fig.~\ref{fig:schematic}a), and the oxide fills the region between the zero
level sets of $\varphi_\mathrm{Si}$ and $\varphi_\mathrm{ox}$ outside the
mask. The unknowns of the solvers are the grid points inside the oxide and the
mask, and the interfaces enter at their crossings with the grid lines
(Section~\ref{sec:solvegrid}), so no volume mesh is built for the
oxidation step.

Each level set is advanced by the level-set equation
\begin{equation}
  \frac{\partial\varphi}{\partial t} + V_n\,|\nabla\varphi| = 0,
  \label{eq:levelset}
\end{equation}
with the normal speed $V_n$ at its interface. The Si/SiO$_2$ interface moves
into the silicon with $v_\mathrm{Si}$ from Eq.~\eqref{eq:vsi}, and each point
of $\varphi_\mathrm{Si}$ moves with the speed of its closest point on the
front.
The oxide surface moves with the velocity of the oxide and the mask surface
with that of the mask. The nitride moves almost rigidly over distances of up
to hundreds of nanometres. After each step, the level set of the mask is
therefore resampled from its shape $\varphi_{\mathrm{N},0}$ at the start of the current
output interval and the displacement $\mathbf{u}$ of the mask accumulated since then,
$\varphi_\mathrm{N}(\mathbf{x})
= \varphi_{\mathrm{N},0}(\mathbf{x} - \mathbf{u}(\mathbf{x}))$, which keeps
its corners sharp. After these moves, a Boolean operation removes any oxide
from the mask
region, and ViennaLS recomputes the values of each level set at the grid
points next to its new zero level set. The stresses of oxide and mask move
with the material as in Eq.~\eqref{eq:maxwell} and Eq.~\eqref{eq:nitride}.

When a run starts from bare silicon, a native oxide of thickness $x_\mathrm{n}
= 2$\,nm is placed on the silicon that no mask covers. An oxide
thinner than three grid cells has too few grid points for the field solves.
At first, every point of the silicon surface therefore grows oxide by the
one-dimensional law with its own linear rate from
Eq.~\eqref{eq:orientation},
\begin{equation}
  X^2 + A(\mathbf{n})\,X = B\left[t + \tau(\mathbf{n})\right], \qquad
  A(\mathbf{n}) = \frac{B}{k_\mathrm{s}(\mathbf{n})} + \frac{B}{h}, \qquad
  \tau(\mathbf{n}) = \frac{x_\mathrm{n}^2 + A(\mathbf{n})\,x_\mathrm{n}}{B},
  \label{eq:startup}
\end{equation}
or by Eq.~\eqref{eq:massoud} with the thin-regime term. The silicon
surface recedes by $1/\alpha$ of the grown oxide and the oxide surface rises
by the rest, and silicon under a mask does not oxidize in this stage. The
stage ends when the oxide on the slowest face reaches three grid cells, and
the solves of Section~\ref{sec:kinetics} to Section~\ref{sec:mask} continue
from
there, with the time of the start-up counted toward the process time.

\subsection{Coupling of diffusion and mechanics}
\label{sec:coupling}

The oxidant diffusion depends on the stress of the flow, which sets the
reaction rate $k_\mathrm{s}$ and the diffusivity $D$ through
Eq.~\eqref{eq:klaw} and Eq.~\eqref{eq:dlaw}, and the flow is driven by the
front
velocity, which depends on the interface concentration through
Eq.~\eqref{eq:vsi}. In each time step, this loop is resolved by a fixed-point
iteration on the pressure and the stress at the grid points
(Fig.~\ref{fig:schematic}b), which ends after its first solve when the
kinetics do not depend on stress. An iteration solves
Eq.~\eqref{eq:diffusion} with the current stress fields and makes one pass of
the viscosity iteration of the mechanics (Section~\ref{sec:mechsolver}) with
the new front velocities. It then mixes the new stress fields with the previous
ones by Aitken's $\Delta^2$ method, with a mixing factor between 0.1 and 1 so
that an update never extrapolates. The iteration stops when the mixed fields
change by less than a tolerance $\epsilon_\mathrm{c}$, measured relative to
the larger of their norm and $k_\mathrm{B}T/V$, where $V$ is the larger
activation volume, because the rates depend on the stress only through
exponentials of $\sigma V/k_\mathrm{B}T$. A final mechanics solve then runs
the viscosity iteration to a relative velocity change of $10^{-4}$ and gives
the velocities with which the interfaces move and with which the time step is
chosen (Section~\ref{sec:timestep}). The simulations of Section~\ref{sec:kao}
to Section~\ref{sec:corner} and of Section~\ref{sec:performance} use
$\epsilon_\mathrm{c} = 2\times10^{-2}$, at most 100 coupling iterations, and
at
most 300 viscosity iterations.

\section{Numerical implementation}
\label{sec:numerics}

The model is implemented in ViennaPS, with the solvers of a time step in
ViennaLS. ViennaPS obtains the rate constants and the material parameters of
Table~\ref{tab:params} for the temperature, the ambient, and the wafer
orientation, grows the native oxide of a run from bare silicon
(Section~\ref{sec:levelset}), and chooses the time steps
(Section~\ref{sec:timestep}). It acts on the level sets of the simulated
structure and identifies the silicon, the oxide, and the mask by their
materials, so an oxidation step continues a simulation on the structure that
earlier etching and deposition steps have produced. ViennaLS carries out each
time step, from the solves of diffusion and mechanics and their coupling
iteration (Section~\ref{sec:coupling}) to the advection of the level sets. It
uses the sparse linear solvers of AMGCL~\cite{Demidov2019} and
Eigen~\cite{Eigen}, assembles and solves the linear systems in parallel on the
CPU with OpenMP, and can solve large systems on a GPU with CUDA
(Section~\ref{sec:gpu}).

\subsection{Solve grid}
\label{sec:solvegrid}

\begin{figure}[!htbp]
  \centering
  \includegraphics[width=\textwidth]{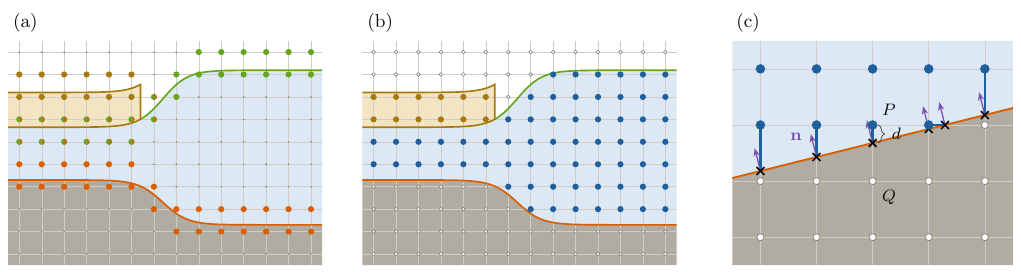}
  \caption{Grid points of a LOCOS structure at the mask edge (not to scale).
  (a) Defined points of the level sets after an advection, in the colours of
  the Si/SiO$_2$ interface (orange), the oxide surface (green), and the mask
  surface (brown). (b) Grid points of the oxide (blue) and the mask (brown)
  after the fill. (c) Crossings (crosses) of the Si/SiO$_2$ interface with the
  grid lines.}
  \label{fig:solvegrid}
\end{figure}

ViennaLS stores values of $\varphi$ only at the grid points next to the zero
level set, which have a neighbour on its other side and lie within one grid
spacing of it. These values are signed Manhattan distances, measured along
the grid lines~\cite{Ertl2009}. After an advection, these are both grid points
of every grid edge that the zero level set crosses. The nearer of the two
keeps its value, and the farther one takes the value of the nearer one plus or
minus one grid spacing, or keeps its own value if it also lies within half a
grid spacing of the interface. The hierarchical run-length encoding keeps
only the sign of all other grid points (Fig.~\ref{fig:solvegrid}a). The
solvers need every grid point of the oxide and of the mask, as unknowns and
to carry the concentration, the pressure, and the stress from one time step
to the next. After each advection,
the level sets of mask and oxide are therefore filled. The fill adds
the grid points next to the defined ones layer by layer, each with the value
of its neighbour less one grid spacing, and for the oxide, it stops at the
Si/SiO$_2$ interface. Every grid point of oxide and mask is then a point of
its level set (Fig.~\ref{fig:solvegrid}b), and the point data of the level
sets keep the fields between the time steps.

A grid point belongs to the oxide when it lies on the oxide side of the Si
front and inside the oxide surface, including the points on these
interfaces, and outside the mask. A grid point between oxide and mask that
neither level set claims, where the staircases of the two surfaces leave one
cell open, also belongs to the oxide. The diffusion solves on the grid points
of the oxide and of a permeable film (Section~\ref{sec:diffsolver}), and the
mechanics on those of oxide and mask, with the velocities on the faces
between them (Section~\ref{sec:mechsolver}). A look-up table maps each grid
index within the bounding box of the defined points of all level sets to its
unknown in these solves, so the stencils find their neighbours as on a
structured grid.
Where the grid line from a point $P$ of a material to its neighbour $Q$
outside it crosses an interface, linear interpolation of the two level-set
values places the crossing at the distance
\begin{equation}
  d = \Delta x\,\frac{|\varphi_P|}{|\varphi_P| + |\varphi_Q|}
  \label{eq:crossing}
\end{equation}
from $P$ (Fig.~\ref{fig:solvegrid}c). The crossings are the boundary points
of the finite-difference stencils, so the boundary conditions act at the
interface itself, between the grid points. Each crossing of the Si front is
an interface point with its own normal, interpolated from the level-set
normals at $P$ and $Q$, its own reaction rate, and its own front speed.

\subsection{Diffusion solver}
\label{sec:diffsolver}

The unknowns of the diffusion solve are the concentrations at the grid points
inside the oxide and inside a permeable film, and along each grid axis, the
stencil couples each of these grid points to its two neighbours. Where the
grid line
leaves the oxide before the next grid point, the stencil uses its crossing
with the interface, Eq.~\eqref{eq:crossing}, in place of the neighbour.
With the distances $d_-$ and $d_+$ to the two neighbours or crossings, the
three-point stencil weights the difference to each side with
$2D_\pm/[d_\pm(d_- + d_+)]$, where $D_\pm$ is the diffusivity of that side.
Between two grid points, it is the harmonic mean of their values, which keeps
the flux continuous where the diffusivity drops from the oxide to a permeable
film.
The boundary conditions give the concentration at a crossing as a linear
function of the value $C_0$ at the grid point. At the surface to the gas,
Eq.~\eqref{eq:bcgas} gives $(gC_0 + hC^*)/(g + h)$ with $g = D/d$ for the
distance $d$ of the crossing. At the Si front, a grid line along the axis $a$
carries only the component of the normal flux along that axis, so
Eq.~\eqref{eq:bcreaction} enters as
$D\,\partial C/\partial x_a = |n_a|\,k_\mathrm{s}C$ with the component $n_a$
of the front normal, and the concentration at the crossing is $gC_0/(g +
|n_a|\,k_\mathrm{s})$. This relation holds exactly for the linear
concentration profile across a planar oxide at any inclination to the grid.
It gives the same interface concentration $C_\mathrm{i}$ on every grid
line that crosses the front near a grid point, from which Eq.~\eqref{eq:vsi}
gives the front speed at each crossing. At a Si$_3$N$_4$ mask, the normal flux
vanishes, Eq.~\eqref{eq:bczero}, and at a mirror plane, the stencil uses the
mirrored neighbour.

The stress laws, Eq.~\eqref{eq:klaw} and Eq.~\eqref{eq:dlaw}, are evaluated
with
the stresses of the last mechanics solve, and the diffusivity at each grid
point is evaluated with the pressure there. The stress at the grid points next
to the Si front carries
the largest discretization error of the mechanics. The diffusivity at
these points and the reaction rate are therefore evaluated with the pressure
and the normal stress
$\sigma_{nn}$ extrapolated along the front normal from the points two and
three cells into the oxide. The stresses at these two points are interpolated
multilinearly from the grid points around them. Where the oxide is too thin for these points, the stresses
of the grid points next to the front are used. The normal stress is then
averaged with that of the neighbouring grid points along the front in six
passes, which removes variations over fewer than about two cells. Through
the mechanics, the reaction law acts back on itself, since a reaction rate
that varies along the front changes the normal stress, and this feedback
grows with the wavenumber of the variation. The averaging bounds its gain at
the scale of the grid, which lets the coupling iteration of
Section~\ref{sec:coupling} converge, and its effect vanishes as the grid is
refined.

The rows at the crossings make the linear system nonsymmetric, and under a
LOCOS mask, the pressure dependence of $D$ spreads its coefficients over
several decades. BiCGSTAB~\cite{vanderVorst1992} preconditioned by smoothed-aggregation
algebraic multigrid (AMG)~\cite{Vanek1996} with ILU0 smoothing, both from AMGCL,
solves it to a relative residual of $10^{-7}$. The solve starts from the
concentrations of the previous step, which the level set of the oxide surface
carries as point data through its advection.

\subsection{Mechanics solver}
\label{sec:mechsolver}

The mechanics of oxide and mask is discretized on a staggered
marker-and-cell (MAC) grid~\cite{Harlow1965} that coincides with the grid of the
level sets, with each grid point at the centre of a cell. The pressure is
defined at the grid points of the oxide, the velocity components on the faces
of the cells, and the shear stresses at the corners of the cells in 2-D and on
their edges in 3-D. A pressure difference between two neighbouring grid
points thus acts directly on the velocity between them, and the discretization
is free of spurious pressure modes. On each face, the momentum
equation balances this pressure difference against the full divergence of the
deviatoric stress with the local viscosity. In the compressible nitride, the
mean stress of Eq.~\eqref{eq:nitride} is computed from the divergence of the
face velocities and enters the momentum equation in place of the pressure.
Oxide
and mask share the face velocities, so velocity and traction are continuous
across their interface, and at a corner shared by the two materials, the
modulus is the harmonic mean over its grid points.

The level sets define the boundaries of the solve. A face whose midpoint lies
on the oxide side of the Si front, judged by the mean of $\varphi_\mathrm{Si}$
at its two grid points, carries an unknown velocity. A face in the silicon
is a ghost, whose velocity is extrapolated linearly from the
neighbouring unknown face and the front velocity
$(\alpha - 1)\,v_\mathrm{Si}\,\mathbf{n}$ at the crossing between them. The
crossing lies at the fraction $\theta$ of the grid spacing that
$\varphi_\mathrm{Si}$ gives, bounded below by 0.2 because the extrapolation
amplifies errors by $1/\theta$. Where the mask rests on bare silicon, its
ghost faces in the silicon have zero velocity. At the surface to the gas,
every face next to a grid point of oxide or mask is an unknown. The normal
stress at a gas point is the stress of the neighbouring solid point,
extrapolated to the value $(\mathbf{P}\boldsymbol{\sigma}\mathbf{P})_{dd}$ at
the crossing, where $\mathbf{P} = \mathbf{I} - \mathbf{n}\mathbf{n}^\mathsf{T}$
projects onto the plane of the surface with its normal $\mathbf{n}$ from the
level set. The surface is thus free of traction, while the stress along it
remains. A corner with two or more gas points lies on the surface and carries
the projected shear $(\mathbf{P}\boldsymbol{\sigma}\mathbf{P})_{ce}$ of its
solid points, plus a residual shear modulus of $10^{-6}$ times that of the
material, which keeps features one cell wide attached. Corners with one gas
point lie at steps of the surface and carry the full shear. At a mirror plane,
the normal velocity is odd and the tangential velocity even under
reflection, which gives $v_n = 0$ and $\sigma_{nt} = 0$.
Section~\ref{S-app:stencils} of the supplementary material lists the
stencils, and Fig.~\ref{S-fig:stencils} shows them on the grid.

Over a time step $\Delta t$, the deviatoric stress of the oxide follows
\begin{equation}
  \mathbf{s} = \xi\,\mathbf{s}_0 + (1 - \xi)\,2\eta\,\dot{\boldsymbol{\varepsilon}},
  \qquad \xi = \exp(-G\,\Delta t/\eta),
  \label{eq:maxwellstep}
\end{equation}
the solution of Eq.~\eqref{eq:maxwell} for a strain rate that stays constant
over the step, where $\mathbf{s}_0$ is the stress of the material point at
the start of the step. The momentum equation treats the viscosity
$(1 - \xi)\,\eta$ implicitly and the divergence of $\xi\,\mathbf{s}_0$ as a known
force. The stress of the nitride is integrated over the step in the same way,
with the
mean stress $\sigma_{\mathrm{m}0} + K\,\Delta t\,\nabla\cdot\mathbf{v}$ and a
deviator that relaxes with $\xi_\mathrm{N} = \exp(-\mu\,\Delta t/\eta_\mathrm{N})$,
and that of an elastic film with $\xi_\mathrm{N} = 1$ and the modulus
$\mu\,\Delta t$.
After an accepted step, the stress moves with the material by a
semi-Lagrangian step. The new stress at each grid point is the end-of-step
stress at its upstream position $\mathbf{x} - \mathbf{v}\,\Delta t$,
interpolated
multilinearly from the grid points of the same material, and the shear
stresses at the corners move in the same way. Oxide whose upstream position
lies in the silicon has formed during the step and starts free of stress. The
level sets of oxide and mask then carry the transported stresses as point data
to the next step.
For the advection of the level sets, the velocity at a grid point is the mean
of the face velocities on its two sides along each axis, and each surface
moves with the velocity of its own material, interpolated multilinearly.

The Eyring viscosity of Eq.~\eqref{eq:eyring} depends on the stress, so each
viscosity iteration solves the linear velocity-pressure system with the
current viscosities and then computes, at every grid point and corner, the
viscosity that belongs to the new strain rate. These viscosities enter the
next iteration through an update of $\ln\eta$ by Anderson
acceleration~\cite{Walker2011} with a history of five iterates. The update
starts with the mean of the old and the new value, restarts when the residual more
than doubles, and keeps the viscosity between $10^{-6}\eta_0$ and $\eta_0$.
Within the conversion zone, $\eta_0$ at each grid point and corner of the
oxide is replaced by the harmonic mean of the zone viscosity over its cell
along the front normal, computed at the start of each mechanics solve from
the current front speeds.

The linear system is equilibrated by scaling its rows and columns. In 2-D, the
sparse LU factorization of Eigen with COLAMD ordering solves it, followed by
two steps of iterative refinement. The ordering and the symbolic analysis are
reused as long as the set of grid points stays the same. Within the coupling
iteration, GMRES with at most 30 iterations, preconditioned by the last
factorization, replaces a new factorization when its solution has a
componentwise backward error below $10^{-6}$. In 3-D, the system is solved by
flexible GMRES (FGMRES)~\cite{Saad1993} with a restart length of 80 and a
block-triangular preconditioner from AMGCL. The preconditioner first solves
the pressure block with the Schur complement formed with the diagonal of the
velocity block, approximated by SPAI0. It then solves the velocity block with
one V-cycle of smoothed-aggregation AMG with ILU0 smoothing, whose near null space
holds one translation per velocity component. On the CPU, the
preconditioner works in single precision, while FGMRES and its residual stay
in double precision. FGMRES stops at a relative residual of $10^{-9}$ in the
final solve of a time step and of $10^{-7}$ within the coupling iteration,
and it starts from the previous solution. The preconditioner is kept for all
solves on the same set of grid points. It is built anew when a solve fails or
when the iteration count of a solve exceeds twice
that of the solve after the last setup by more than a fixed margin. This
margin allows for the few extra iterations that a short solve can take while
the preconditioner is still effective.

\subsection{GPU acceleration}
\label{sec:gpu}

On a GPU, the BiCGSTAB solve of the diffusion and, in 3-D, the FGMRES solve of
the mechanics run with the CUDA backend of AMGCL. Each GPU solve uses the
solver, preconditioner, parameters, and stopping test of its CPU counterpart
on the same matrix, so that a run takes the same time steps and viscosity
iterations on the GPU as on the CPU (Section~\ref{sec:benchmark}). In 2-D,
the mechanics is solved on the CPU, since the sparse LU factorization of
Section~\ref{sec:mechsolver} is faster than an iterative solve for these
systems. Diffusion systems of at least 20\,000 grid points and 3-D mechanics
systems of at least 20\,000 unknowns are solved on the GPU, and smaller systems
on the CPU. For small systems, the fixed cost of a GPU solve for
copying the matrix and the hierarchy to the GPU and for launching its kernels
outweighs the gain from its faster iterations.

The matrices are assembled on the CPU, where AMGCL also builds the AMG
hierarchies for all of its backends. After AMGCL has copied them to the
GPU, the GPU carries out the Krylov iterations and the V-cycles, which take
most of the time of a 3-D mechanics solve on the CPU. The matrix of the 3-D
mechanics stays on the GPU between the solves on one set of grid points.
When its pattern is unchanged, only its values are copied, which avoids the
transfer of the pattern in the many solves of the coupling and viscosity
iterations. On the LOCOS systems with the conversion zone, the Krylov solves
converge reliably with ILU0 smoothing and exact triangular solves in the
V-cycles. On the GPU, the cuSPARSE library of CUDA therefore computes the ILU0 factors
of each level and solves their triangular systems exactly, as the CPU does,
with the whole preconditioner in double precision.

\subsection{Time step and grid spacing}
\label{sec:timestep}

ViennaLS advances the level sets by Eq.~\eqref{eq:levelset} with the
first-order Engquist-Osher upwind scheme~\cite{Engquist1981} and a forward Euler
step (Section~\ref{S-app:stencils} of the supplementary material). The CFL condition $\Delta t \le c\,\Delta x/v_\mathrm{max}$ with
$c = 0.499$ keeps every interface within half a grid cell per step. The
fields depend on $\Delta t$ through the stress update of
Eq.~\eqref{eq:maxwellstep}, so the step is chosen before the fields are solved.
Each step starts from the CFL step of the last accepted solve, at most twice
the last step, and at most the time left to the next output. The first step of
a run is the CFL step of the oxide surface over an oxide of zero thickness,
$(\alpha - 1)\,v_\mathrm{Si}$ from Eq.~\eqref{eq:vsi} with
$C_\mathrm{i} = C^*$, and at most 0.004\,h, and later output intervals start
from the step that the previous interval reached. When the speeds of a solve
call for a shorter step, the fields are solved again with the shorter step,
and the step is accepted once the speeds of the new solve allow it. A coupled
solve that does not converge halves the step, within at most 16 attempts per
step.

With the thin-regime term of Eq.~\eqref{eq:thinfactor}, the step is also
limited so that this term changes little within a step. The interface moves
with the growth rate at
the start of the step, while the enhancement
$E = (C_1 e^{-X/L_1} + C_2 e^{-X/L_2})/(B/A)$ decays over $L_1$ of 0.8\,nm to
1.2\,nm and $L_2 = 6.9$\,nm on (100) silicon, lengths comparable with the
growth in one CFL step. At every crossing of the Si front, the step therefore
obeys
\begin{equation}
  \Delta t \le \frac{0.01}{(|\mathrm{d}E/\mathrm{d}X|/Q)\,\mathrm{d}X/\mathrm{d}t},
  \label{eq:thinstep}
\end{equation}
with $Q$ from Eq.~\eqref{eq:thinfactor} and $\mathrm{d}X/\mathrm{d}t$ equal
to $\alpha$ times the front speed of the crossing. The contribution
of the term then changes by at most 1\,\% of the growth rate per step. The limit shortens the
steps while the oxide is thin and lifts as it thickens, and a slow front under
a mask or film sets a long limit.

The grid spacing $\Delta x$ sets the resolution of the interfaces and of all
fields. Since the field solves start only once the oxide spans three cells
(Section~\ref{sec:levelset}), a fine grid is needed only while the oxide is
thin, so the grid can be
coarsened once during a run. When the thinnest oxide, measured along the
vertical grid
lines, spans twice a chosen coarse spacing, all level sets of the domain are
resampled onto the coarse grid. The stored fields are carried over to it, and
the run continues there (Section~\ref{S-sec:coarsening} of the supplementary
material). The run of Section~\ref{sec:drob} uses this coarsening,
and Section~\ref{sec:convergence} shows how the results depend on $\Delta x$.

\section{Verification and validation}
\label{sec:vv}

\subsection{Verification}
\label{sec:verification}

Each part of the model is verified against exact solutions of its equations,
and Section~\ref{S-sec:verification} of the supplementary material describes
the tests, with their largest deviations in Table~\ref{S-tab:verification}.
The computed front speed around a Si cylinder equals that of steady radial
diffusion within 0.05\,\%. Pre-stressed films on planar Si surfaces
at slopes of 0, 0.5, and 1 against the grid stay in equilibrium, and the old
oxide of a growing film keeps its decaying pre-stress within 0.2\,\%. The
computed flow around a Si cylinder keeps the radial symmetry of the exact flow
within 2.3\,\% on a 10\,nm grid. The relaxation and the bending of the nitride
follow their exact solutions within 0.04\,\%, and the computed decay length of
the oxidant under an impermeable mask converges at first order in the grid
spacing. In a coupled test on a Si cylinder, the final radius of the Si lies
within 0.7\,nm of that of the 1-D radial model of Section~\ref{sec:kao}.

\begin{figure}[!htbp]
  \centering
  \includegraphics[width=0.49\textwidth]{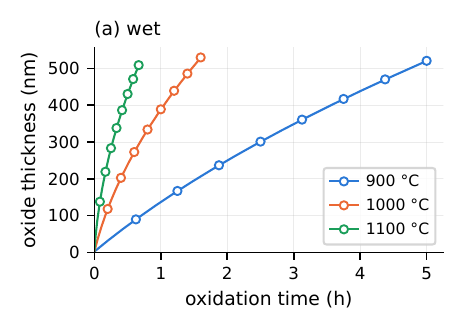}\hfill
\includegraphics[width=0.49\textwidth]{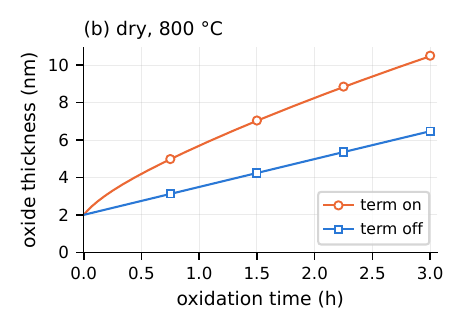}\\[1ex]
\includegraphics[width=0.49\textwidth]{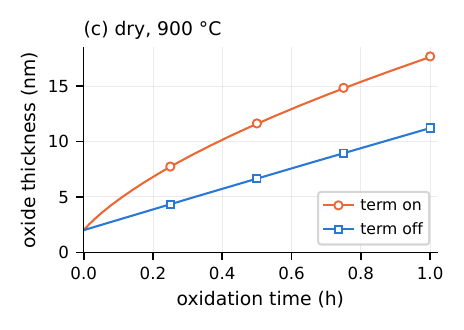}\hfill
\includegraphics[width=0.49\textwidth]{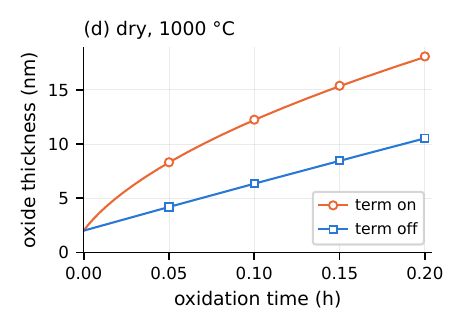}
  \caption{Oxide thickness on planar (100) silicon against the oxidation time,
  computed (symbols) and from the one-dimensional laws (lines), for (a) wet
  oxidation and for dry oxidation at (b) 800\,\textdegree C, (c)
  900\,\textdegree C, and (d) 1000\,\textdegree C, with and without the
  thin-regime term.}
  \label{fig:planar}
\end{figure}

On a planar wafer, the full model has to reproduce the one-dimensional laws
of Section~\ref{sec:kinetics}. The computed front speed of a planar film
equals that of Eq.~\eqref{eq:dealgrove}, or of Eq.~\eqref{eq:massoud} with
the thin-regime term, within a relative $3\times10^{-7}$. Wet and dry runs
from bare (100) silicon (Section~\ref{S-sec:verification} of the
supplementary material) therefore deviate from these laws only by the error
of the forward Euler step of Section~\ref{sec:timestep}, at most 0.45\,\%
(Fig.~\ref{fig:planar}).

\subsection{Curved-surface retardation}
\label{sec:kao}

Kao et al.~\cite{Kao1987} oxidized cylinders and holes in (100) silicon in
steam at 800\,\textdegree C to 1200\,\textdegree C and in dry oxygen at
900\,\textdegree C to 1200\,\textdegree C and measured the oxide thickness by
SEM. On flat surfaces, these oxidations grow nominally 500\,nm of oxide in
steam and 350\,nm in dry oxygen. The 101 points digitized from their figures give the oxide
thickness on the curved surfaces, normalized to that on a flat surface,
against the inverse radius of the silicon surface after oxidation. The oxide
is thinner on smaller radii, at lower temperatures, and on concave surfaces,
where the retardation persists up to radii of 10\,$\upmu$m.

Seven parameters of the model are calibrated on these points by minimizing the
sum of the squared deviations between the measured normalized thicknesses and
those of a 1-D radial model of the cylinder. The 1-D model takes less than a
second per run against minutes to hours for a 2-D run. Its flow and stress
follow the plastic analysis of cylinder oxidation by Rafferty and
Dutton~\cite{Rafferty1989cylinder}, an incompressible radial flow of an oxide
with the viscosity of Eq.~\eqref{eq:eyring}. To this flow, the 1-D model adds
steady radial diffusion of the oxidant and the stress laws of
Eq.~\eqref{eq:klaw} and Eq.~\eqref{eq:dlaw}. The oxide of the 1-D model is purely viscous. The
calibration therefore adds to each 1-D value the difference between the 2-D
and 1-D results at that point, which accounts for the elasticity of the 2-D
model. With this correction, the calibrated dry $V_D$ holds for the shear
modulus of Table~\ref{tab:params} (Section~\ref{S-sec:kaofit} of the
supplementary material). The seven
parameters are the reaction activation volume $V_k$ of Eq.~\eqref{eq:klaw},
which both oxidants share, and, for each oxidant, the diffusion activation
volume $V_D$ of Eq.~\eqref{eq:dlaw} and the parameters $\eta_\mathrm{ref}$
and $E_\eta$ of the oxide viscosity in Eq.~\eqref{eq:arrhenius}.
Table~\ref{tab:kaocal} lists their values and standard errors.

\begin{table}[!htbp]
  \centering
  \caption{Parameters calibrated on the oxidized cylinders and holes of Kao et
  al.~\cite{Kao1987}, with their standard errors.}
  \label{tab:kaocal}
  \small
  \begin{tabular}{@{}lllll@{}}
    \toprule
    Quantity & Symbol & Equation & Value & Standard error\\
    \midrule
    Reaction activation volume, wet and dry & $V_k$ & \eqref{eq:klaw} &
      10\,\AA$^3$ & 1.1\,\AA$^3$\\
    Diffusion activation volume, wet & $V_D$ & \eqref{eq:dlaw} &
      42\,\AA$^3$ & 4.5\,\AA$^3$\\
    Diffusion activation volume, dry & $V_D$ & \eqref{eq:dlaw} &
      25.5\,\AA$^3$ & 1.1\,\AA$^3$\\
    Oxide viscosity at 1000\,\textdegree C, wet & $\eta_\mathrm{ref}$ &
      \eqref{eq:arrhenius} & $3.96\times10^{13}$\,Pa\,s & factor 1.6\\
    Oxide viscosity at 1000\,\textdegree C, dry & $\eta_\mathrm{ref}$ &
      \eqref{eq:arrhenius} & $1.08\times10^{17}$\,Pa\,s & set$^\mathrm{a}$\\
    Activation energy of the oxide viscosity, wet & $E_\eta$ &
      \eqref{eq:arrhenius} & 4.66\,eV & 0.40\,eV\\
    Activation energy of the oxide viscosity, dry & $E_\eta$ &
      \eqref{eq:arrhenius} & 6.73\,eV & 0.33\,eV\\
    \bottomrule
    \multicolumn{5}{@{}l}{\footnotesize $^\mathrm{a}$Set to the lowest value
      within one standard deviation of the optimum
      (Section~\ref{S-sec:kaofit}).}\\
  \end{tabular}
\end{table}

\begin{figure}[!htbp]
  \centering
  \includegraphics[width=\textwidth]{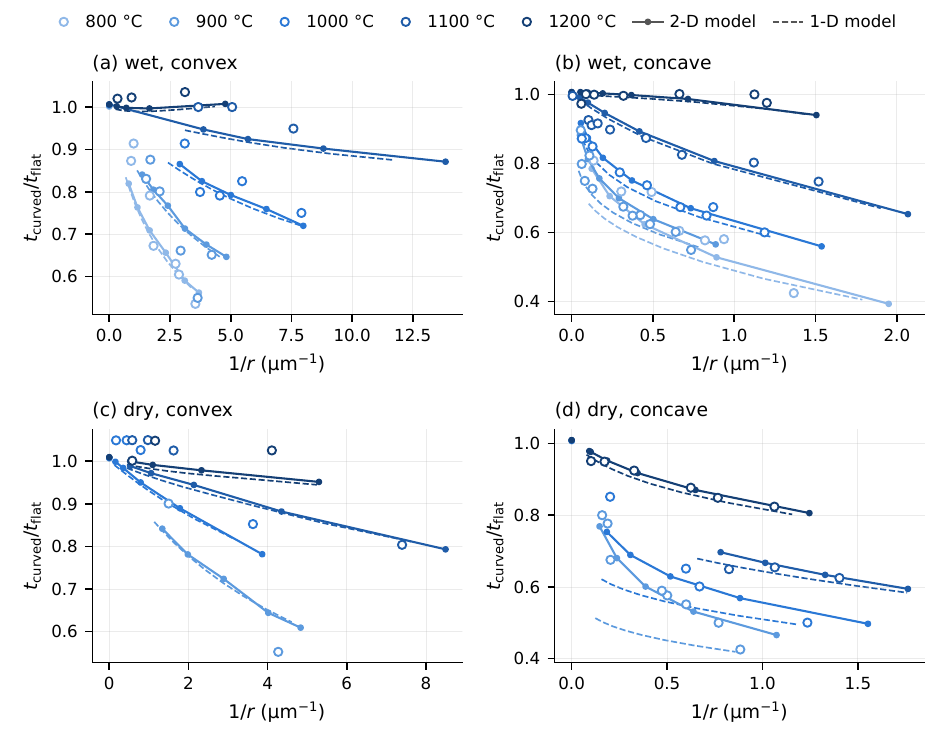}
  \caption{Normalized oxide thickness on the cylinders (a, c) and holes (b,
  d) of Kao et al.~\cite{Kao1987} after wet (a, b) and dry (c, d) oxidation,
  measured (open circles) and computed, against the inverse radius $1/r$ of the
  Si surface after oxidation.}
  \label{fig:kao}
\end{figure}

For the comparison with the measurements, each 2-D run oxidizes the
cross-section of one cylinder or hole from bare silicon. As in the model of
Kao et al.~\cite{Kao1988}, the whole curved surface oxidizes with the linear
rate of (100) silicon, $r = 1$ in Eq.~\eqref{eq:orientation}.
Section~\ref{S-sec:kaofit} of the supplementary material describes the setup
of these runs and their grid dependence. Figure~\ref{fig:kao} compares the 2-D runs with the experimental data. Over all 101 points,
the rms deviation is 0.046 with a mean deviation of $-0.007$, and the computed
retardation follows the measured trends with radius, temperature, and
curvature. The largest deviations, 0.14 and $-0.13$, occur on convex cylinders in
steam (Section~\ref{S-sec:kaofit}). Eleven convex points in dry oxygen at
1000\,\textdegree C to 1200\,\textdegree C and in steam at 1200\,\textdegree C
lie 2\,\% to 5\,\% above the flat thickness, an enhancement that Kao et al.\
noted on convex surfaces~\cite{Kao1987}. In their model, a solubility raised
by the tension in the oxide produces this enhancement~\cite{Kao1988}. In the
model described here, the stress laws only lower the rates, so it gives 0.95
to 1.00 at these points.

\subsection{LOCOS bird's beak}
\label{sec:locos}

In LOCOS, the oxidant diffuses through the pad oxide under the nitride mask,
the growing oxide lifts and bends the nitride, and the stress in the oxide
retards the growth, so the shape of the bird's beak tests the coupled model
as a whole. Senez et al.~\cite{Senez2000} show SEM cross-sections of plain
LOCOS structures, with a pad oxide 15\,nm thick and nitride lines at a pitch
of 2\,$\upmu$m, after wet oxidation at 920\,\textdegree C for 390\,min and at
1000\,\textdegree C for 180\,min. Each 2-D run covers half a pitch between
mirror planes on a 2.5\,nm grid, with a nitride line 0.12\,$\upmu$m thick and
1\,$\upmu$m long on the pad oxide. Its Si/SiO$_2$ interface is
compared with points read from the SEM images (Section~\ref{S-sec:runs} of
the supplementary material). Figure~\ref{fig:locos} shows the computed profiles with these points, and the
computed Si/SiO$_2$ interface lies 20\,nm rms and 14\,nm rms from the measured
points at 920\,\textdegree C and 1000\,\textdegree C.

Along the beak, from 0.18\,$\upmu$m inside the nitride edge to
0.07\,$\upmu$m outside it, the oxide at the Si interface is under a mean
pressure of 0.23\,GPa at 920\,\textdegree C and 0.18\,GPa at
1000\,\textdegree C in the last time step. There, the stress laws of
Eq.~\eqref{eq:klaw} and Eq.~\eqref{eq:dlaw} lower the reaction rate to 0.82
and 0.85 and the diffusivity to 0.60 and 0.68 of their stress-free values on
average. More
than 0.40\,$\upmu$m inside the nitride edge, the oxide at the interface is
in tension at both temperatures, and both rates keep their stress-free values.

Figure~\ref{fig:locosvel} shows the pressure in the oxide and the velocity of
oxide and nitride in the last time step of the 1000\,\textdegree C run. In the field, the oxide moves upward as a
layer, lifted by the oxide that forms at the Si front, and at the field
centre, its vertical speed varies by less than a tenth through the thickness.
Along the beak, the new oxide leaves the front along the front normal, which
tilts toward the field, so the oxide there moves upward and outward. The
nitride on this oxide is lifted and tilted as a stiff plate, whose speed rises
from
0.026\,$\upmu$m/h at the line centre to 0.069\,$\upmu$m/h at its tip. A
rigid lift and rotation fitted to its velocity leave an rms residual of
3.6\,\% of its rms speed. The residual is largest near the line centre, where
the mirror plane allows no rotation of the nitride, which bends there. There,
the oxide under the nitride is in tension of about 1.6\,GPa, since it is
bonded to the nitride and the silicon and holds the nitride down against the
compressed oxide along the beak.

\begin{figure}[!htbp]
  \centering
  \includegraphics[width=\textwidth]{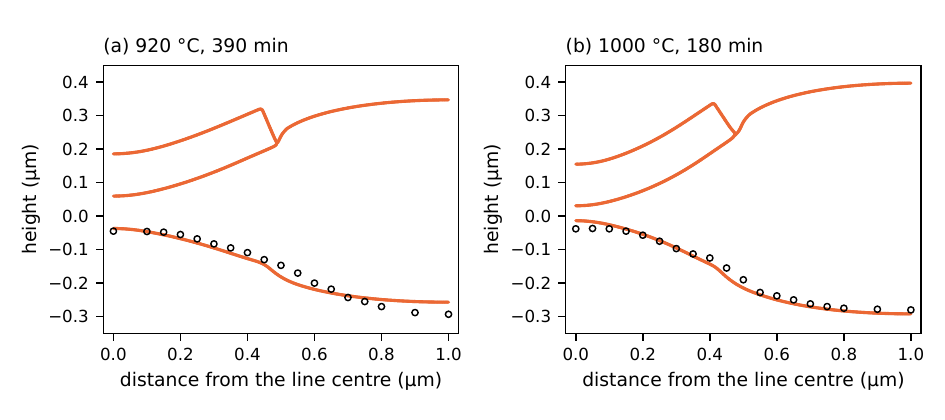}
  \caption{Computed Si/SiO$_2$ interface, nitride outline, and oxide surface
  (orange) of the LOCOS structures of Senez et al.~\cite{Senez2000} after wet
  oxidation at (a) 920\,\textdegree C and (b) 1000\,\textdegree C, with the
  Si/SiO$_2$ interface read from the SEM images in their Fig.~7 (black
  circles). Heights are measured from the original Si surface.}
  \label{fig:locos}
\end{figure}

\begin{figure}[!htbp]
  \centering
  \includegraphics[width=0.75\textwidth]{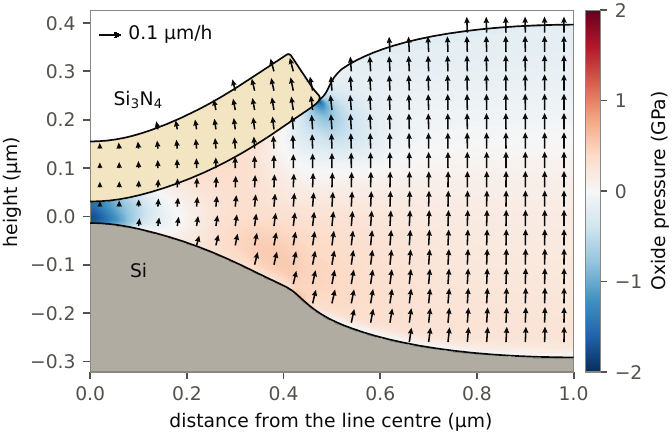}
  \caption{Pressure in the oxide and velocity of oxide and nitride in the last
  time step of the run of Fig.~\ref{fig:locos}b. The colour gives the
  pressure, positive under compression, and the arrows the velocity at every
  16th grid point, on one scale for oxide and nitride.}
  \label{fig:locosvel}
\end{figure}

\subsection{LOCOS with a permeable Al$_2$O$_3$ mask}
\label{sec:drob}

Drob et al.~\cite{Drob2025} used Al$_2$O$_3$ films grown by atomic layer
deposition (ALD) on (100) silicon as the oxidation mask for LOCOS and oxidized
the samples in dry oxygen at 1000\,\textdegree C. They show a SEM
cross-section of a sample with a film 11.5\,nm thick, in which the oxide is
149.0\,nm thick in the open region and 15.4\,nm under the film. In contrast
to the nitride of Section~\ref{sec:locos}, this mask lets the oxidant
through, so oxide grows under the whole mask and lifts and bends it.

\begin{figure}[!htbp]
  \centering
  \includegraphics[width=\textwidth]{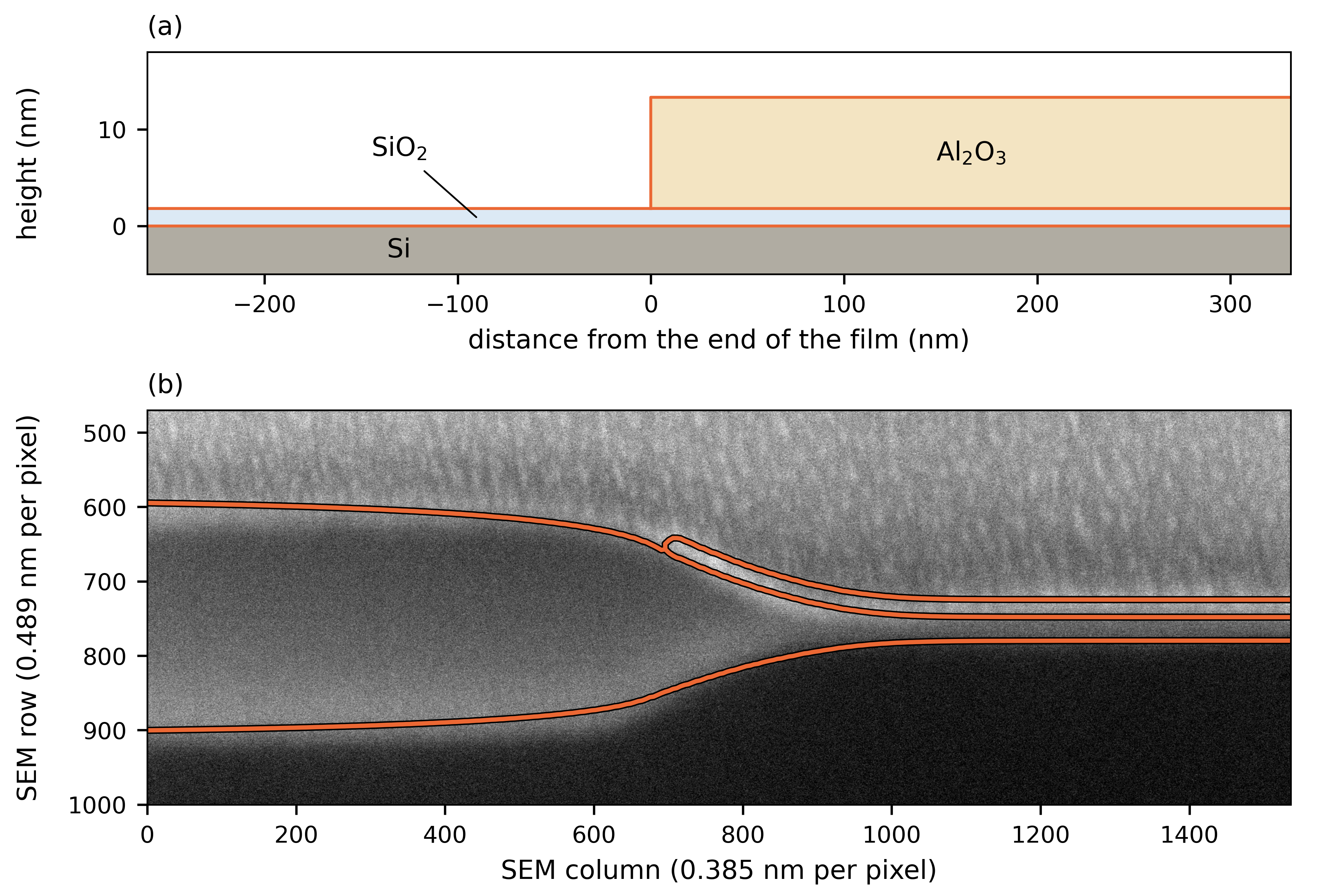}
  \caption{(a) Start of the run, at the horizontal scale of (b) with heights
  drawn five times enlarged. (b) SEM image of Drob et
  al.~\cite{Drob2025} (raw image provided by S.~Calvez, LAAS-CNRS, contrast
  stretched),
  with the open region on the left and the film on the right. The
  computed oxide surface, Si/SiO$_2$ interface, and Al$_2$O$_3$ film after
  3\,h are drawn in orange. The computed profile is placed
  horizontally at $e = 0.5$ and vertically at the Si/SiO$_2$ interface traced
  far under the film, shifted down by 5.5\,nm onto the boundaries seen in the
  image.}
  \label{fig:drob}
\end{figure}

The oxide profile of this sample is computed in 2-D and compared
with the image through the normalized excess thickness
$e = (X - X_\mathrm{f})/(X_\mathrm{o} - X_\mathrm{f})$ as a function of the
distance from the point where $e = 0.5$. Here, $X$ is the oxide thickness,
and $X_\mathrm{f}$ and $X_\mathrm{o}$ are its plateau values under the film
and in the open region. The run covers a cell 1\,$\upmu$m wide between
mirror planes, with a native oxide 1.8\,nm thick on the silicon and the film
over one half of it (Fig.~\ref{fig:drob}a). The film is modelled as permeable to the oxidant
(Section~\ref{sec:kinetics}) and elastic (Section~\ref{sec:mask}), with
$E = 170$\,GPa and $\nu = 0.24$~\cite{Tripp2006,Ylivaara2014}. The rate
constants and the film permeability are set for the experiment, with
$D/k_\mathrm{s} = 37$\,nm (Section~\ref{S-sec:runs} of the supplementary
material). The run oxidizes for 3\,h, the time after which the Deal-Grove fit
of Drob et al.\ to their uncoated samples gives the open oxide of the image.

Figure~\ref{fig:drob}b shows the computed profile on the SEM image. The run
gives 152.2\,nm of open oxide against 149.0\,nm in the image and, as in the
image, 15.4\,nm of oxide under the film. The computed transition between the
two thicknesses is wider than the measured one, most of all toward the open
region, where $e$ reaches 0.9 at 128\,nm from the point where $e = 0.5$,
against 46\,nm in the image. Within 150\,nm of this point, the computed $e$
deviates from the traced one by 0.099 rms (Section~\ref{S-sec:runs} of the
supplementary material). The stress laws, however, were calibrated on
cylinders and holes with radii of at least 0.13\,$\upmu$m and
0.66\,$\upmu$m (Fig.~\ref{fig:kao}), while the Si/SiO$_2$ interface of this
sample falls by 64\,nm within about 100\,nm.

\subsection{3-D LOCOS at a nitride corner}
\label{sec:corner}

At the corner of a nitride island, the oxidant reaches the silicon under the
nitride from two sides, and the oxide and its stress vary in all three
directions. The run of this section covers a domain of
0.5\,$\upmu$m~$\times$~0.5\,$\upmu$m between mirror planes, which represents
a square array of nitride islands 0.5\,$\upmu$m wide at a pitch of
1\,$\upmu$m. The nitride is 50\,nm thick and lies on a pad oxide of 15\,nm. Wet
oxidation at 1000\,\textdegree C for 0.25\,h grows a planar oxide from
15\,nm to 149\,nm. On a 5\,nm grid, the run takes 32 adaptive time steps
and 71\,min with 16 CPU threads on one node of a computing cluster.

\begin{figure}[!htbp]
  \centering
  \includegraphics[width=\textwidth]{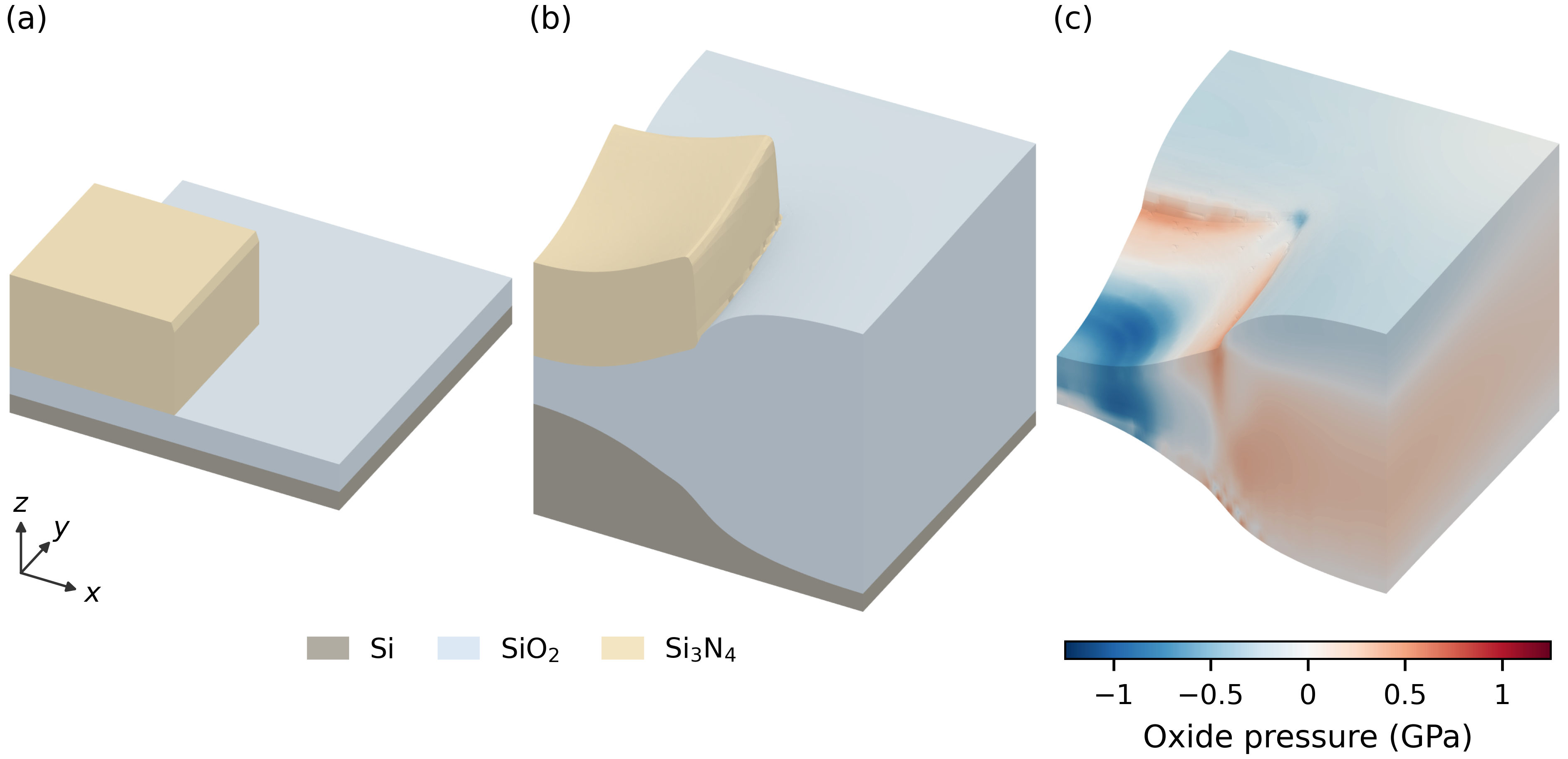}
  \caption{3-D LOCOS at the corner of a nitride island, (a) at the start and
  (b) after 0.25\,h, and (c) the oxide after 0.25\,h with the nitride hidden,
  coloured by its pressure in the last time step one grid cell below its
  surface. The centre of the
  island lies on the front left vertical edge of the domain, and heights are
  drawn three times enlarged.}
  \label{fig:corner}
\end{figure}

Figure~\ref{fig:corner} shows the structure before and after oxidation, with
the nitride lifted most at its corner. On the diagonal, 10\,nm inside both
edges, the oxide is 113.4\,nm thick and has raised the nitride by 54.7\,nm.
At 10\,nm inside a straight edge, 0.25\,$\upmu$m from the corner, the oxide
thickness and the lift of the nitride are 79.9\,nm and 35.0\,nm, and at the
centre of the island, they are 26\,nm and 5.9\,nm. The nitride therefore bends upward toward its edges.

In the windows, the oxide stays within 1\,\% of planar growth up to 0.1\,h,
when it is 76\,nm thick, and then falls behind. After 0.25\,h, it is 145\,nm
thick at the centre of the open square between four islands and 141\,nm
midway between two straight edges, against 149\,nm for a planar oxide.
Midway between the straight edges, the lower half of the oxide is compressed
by up to 0.3\,GPa, which lowers the diffusivity by up to a factor of 2
through Eq.~\eqref{eq:dlaw}. There the oxidant concentration at the Si
interface is 0.51 of its value at the surface, against 0.60 across a planar
oxide of the same thickness. This is the thinning of the field oxide in
narrow LOCOS windows that Hui et al.~\cite{Hui1985} reported and that Lutze
et al.~\cite{Lutze1990} traced to compressive stress in the field oxide, in
experiments with field oxides of 550 and about 800\,nm.

The stress in the oxide changes its pattern as the oxide grows. In the time
step ending at 0.05\,h, the oxide is compressed most at its top under the
nitride edges, where it pushes against the nitride, and more along a straight
edge than at the corner. As the oxide thickens, the stresses fall, and most of
the compression moves to the Si interface. Further
inside, under the nitride, the oxide is in tension, most near the diagonal.
Figure~\ref{fig:corner}c shows the pressure in the last time step one grid
cell below the oxide surface. There, the oxide under the nitride is compressed
by up to 0.5\,GPa within 70\,nm of a straight edge and in tension by up to
1.0\,GPa on the diagonal more than 0.1\,$\upmu$m inside both edges.

\section{Performance}
\label{sec:performance}

\subsection{Adaptive time step}
\label{sec:adaptive}

The adaptive time step of Section~\ref{sec:timestep} follows the largest
interface speed of its own solve. The step can instead be bounded for the
whole run by the speed of the oxide surface over an oxide of zero thickness,
which sets the first step in Section~\ref{sec:timestep} and bounds the growth
speed from above.
Table~\ref{tab:adaptive} compares the two bounds in pairs of 2-D runs, and
the two runs of a pair differ only in the bound. The
LOCOS pair repeats the wet oxidation at 1000\,\textdegree C for 3\,h of
Fig.~\ref{fig:locos}b, in a cell 1\,$\upmu$m wide and 1.15\,$\upmu$m high
with a grid spacing of 2.5\,nm. The nitride in this cell is 0.12\,$\upmu$m
thick and lies on a pad oxide 15\,nm thick. The two pairs with the Al$_2$O$_3$ mask use the cell of
Section~\ref{sec:drob}, 1\,$\upmu$m wide and 0.35\,$\upmu$m high, with a
grid spacing of 0.6\,nm that is coarsened to 1.2\,nm. The film in this cell
is 11.5\,nm thick and lies on a native oxide 1.8\,nm thick. They oxidize in dry oxygen at
1000\,\textdegree C for 6\,h with $\gamma = 180$ for the film, without and
with the thin-regime
term of Eq.~\eqref{eq:massoud} (Section~\ref{S-sec:comparisons} of the
supplementary material). All runs used 16 threads on 8 cores of cluster nodes
with two AMD EPYC 9355 processors. With the adaptive step, the runs take
21\,\% to 64\,\% of the steps and 17\,\% to 57\,\% of the wall time, while
their Si/SiO$_2$ interfaces agree within 0.34\,nm after oxidation.
In the LOCOS pair, the fixed bound keeps the step at 11\,s, while
the adaptive step grows from about 16\,s in the first tenth of the run to
51\,s in the last, as the field oxide thickens and its growth slows. With the
thin-regime term, the speed of the fixed bound contains the factor
$k_\mathrm{s}'/k_\mathrm{s} \approx 10$ of Eq.~\eqref{eq:thinfactor} at zero
thickness, and the fixed step is at most 4.2\,s before and 8.4\,s after the
grid is coarsened. In the adaptive run, the step limit of
Eq.~\eqref{eq:thinstep} sets almost every step, and half of the steps fall in
the first 0.5\,h.

\begin{table}[!htbp]
  \centering
  \caption{Time steps and wall times of the 2-D runs with the fixed step bound
  and with the adaptive step, and the largest vertical distance between the Si/SiO$_2$
  interfaces of the two runs after oxidation.}
  \label{tab:adaptive}
  \small
  \begin{tabular}{@{}lccccc@{}}
    \toprule
    Case & \multicolumn{2}{c}{Time steps} & \multicolumn{2}{c}{Wall time (min)}
      & Interface\\
    \cmidrule(lr){2-3}\cmidrule(lr){4-5}
    & fixed & adaptive & fixed & adaptive & distance (nm)\\
    \midrule
    LOCOS, wet 1000\,\textdegree C, 3\,h & 1008 & 320 & 171 & 95 & 0.34\\
    Al$_2$O$_3$ mask, dry 1000\,\textdegree C, 6\,h & 275 & 176 & 27 & 15 & 0.04\\
    Al$_2$O$_3$ mask, dry 1000\,\textdegree C, 6\,h, Eq.~\eqref{eq:massoud} & 2811 & 590 & 251 & 44 & 0.22\\
    \bottomrule
  \end{tabular}
\end{table}

\subsection{GPU benchmark}
\label{sec:benchmark}

The GPU solvers of Section~\ref{sec:gpu} were timed on the 3-D LOCOS corner
of Section~\ref{sec:corner}
over its first 0.05\,h, at grid spacings of 5\,nm, 3.125\,nm, and 2.5\,nm. The largest
mechanics systems of these runs have 104\,000, 431\,000, and 850\,000 grid
points and the largest diffusion systems 79\,000, 329\,000, and 649\,000.
The runs take 9, 13, and 16 time steps with 73, 117, and 140 mechanics solves.
The CPU runs used one node of a computing cluster with two AMD EPYC 9355
processors of 32 cores each, reserved for these runs, with 16 threads on 8 of
its cores. The GPU runs used a desktop PC with an Intel Core i7-10700
processor of 8 cores and an NVIDIA GeForce RTX 5070 Ti GPU with 16\,GB of
memory, with 16 threads on the 8 cores. This PC also ran the 5\,nm grid with
all solves on its CPU only. Both computers ran the same build of ViennaPS and
ViennaLS, compiled with CUDA 12.0.

\begin{figure}[!htbp]
  \centering
  \includegraphics[width=\textwidth]{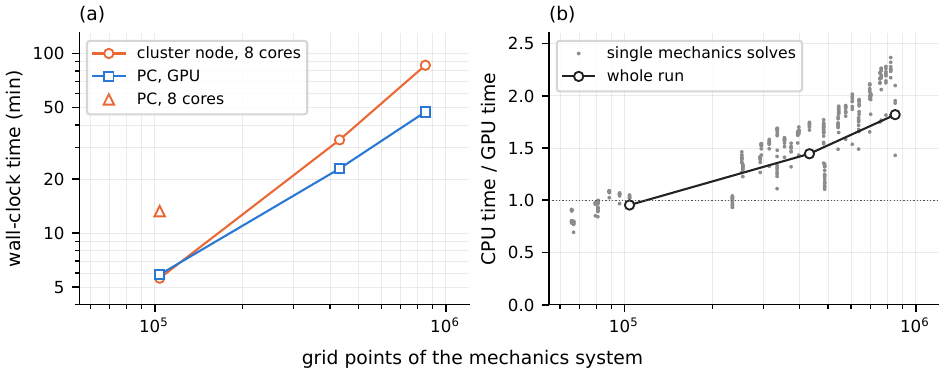}
  \caption{Wall-clock time and speedup of the GPU solvers on the 3-D LOCOS
  corner of Section~\ref{sec:corner} over its first 0.05\,h. (a) Wall-clock
  time of the whole run against the largest mechanics system of the run. (b)
  Ratio of the CPU time on the cluster node and the GPU time on the PC for
  each mechanics solve and for the whole runs. The dotted line marks equal
  times.}
  \label{fig:gpu}
\end{figure}

On the 5\,nm, 3.125\,nm, and 2.5\,nm grids, the runs take 5.9\,min, 23\,min, and 47\,min on the
PC with its GPU and 5.6\,min, 33\,min, and 86\,min on the cluster node
(Fig.~\ref{fig:gpu}a). The GPU runs thus take 5\,\% longer than the cluster runs on the 5\,nm grid
and are 1.44 and 1.82 times as fast on the 3.125\,nm and 2.5\,nm grids. With all solves on the CPU of the PC, the 5\,nm run takes 13.3\,min,
2.25 times as long as with its GPU. The mechanics take 95\,\% to 97\,\% of the
wall time of the CPU runs, and the gain of the GPU grows with the size of the
mechanics system (Fig.~\ref{fig:gpu}b). For single mechanics solves, the
ratio of the CPU and GPU times rises from 0.8 at 66\,000 grid points to 1
near 90\,000 and to 2.2 above 700\,000. The diffusion solves take 1\,\% to
2\,\% of the wall time of all runs and are 1.2 to 1.6 times faster on the
cluster node than on the GPU. They converge within a few iterations, and
their AMG setup on the CPU takes a large part of their time. The rest of each
time step, made up of the
remaining work of the coupling loop, the level-set advection, and the output,
runs on the CPU also in the GPU runs and takes 4.5\,\% to 6.3\,\% of their wall
time. On the 3.125\,nm grid, the GPU held at most 6.2\,GB, and the
2.5\,nm run also fits in its memory, while the host used at most 12\,GB in
the GPU runs and 15\,GB in the CPU runs.

The GPU and CPU runs take the same time steps, with the same number of
viscosity iterations in every mechanics solve, on all three grids. Their
interfaces agree to 0.001\,nm, and repeated runs on the 5\,nm grid reproduce
their wall times within 2\,\% (Section~\ref{S-sec:comparisons} of the
supplementary material).

\subsection{Convergence}
\label{sec:convergence}

The iteration counts of the Kao cylinders of Fig.~\ref{fig:kao}, the LOCOS
runs of
Fig.~\ref{fig:locos}, the run of Section~\ref{sec:drob}, and the 3-D
corner of Section~\ref{sec:corner} show how the iterations within a time
step converge. The coupling loop of
Section~\ref{sec:coupling} takes a median of 6 to 8 iterations per solve,
and the final mechanics solve then reaches the relative velocity change of
$10^{-4}$ after a median of 5 to 6 further viscosity iterations. A time step
takes a median of 11 viscosity iterations on the dry and on the wet Kao
cylinders and with the Al$_2$O$_3$ mask, 14 and 13 in the LOCOS runs at 920\,\textdegree C and
1000\,\textdegree C, and 13 at the 3-D corner. Steps whose fields are solved
only once take at most 20 viscosity iterations. In up to
16\,\% of the steps, the CFL condition shortens the step and the fields are
solved again, and these steps take up to 184 viscosity iterations. All coupling loops and
mechanics solves reached their tolerances, the coupling loop after at most
38 iterations and the final mechanics solve after at most 12, well within
the limits of 100 and 300.

\begin{figure}[!htbp]
  \centering
  \includegraphics[width=\textwidth]{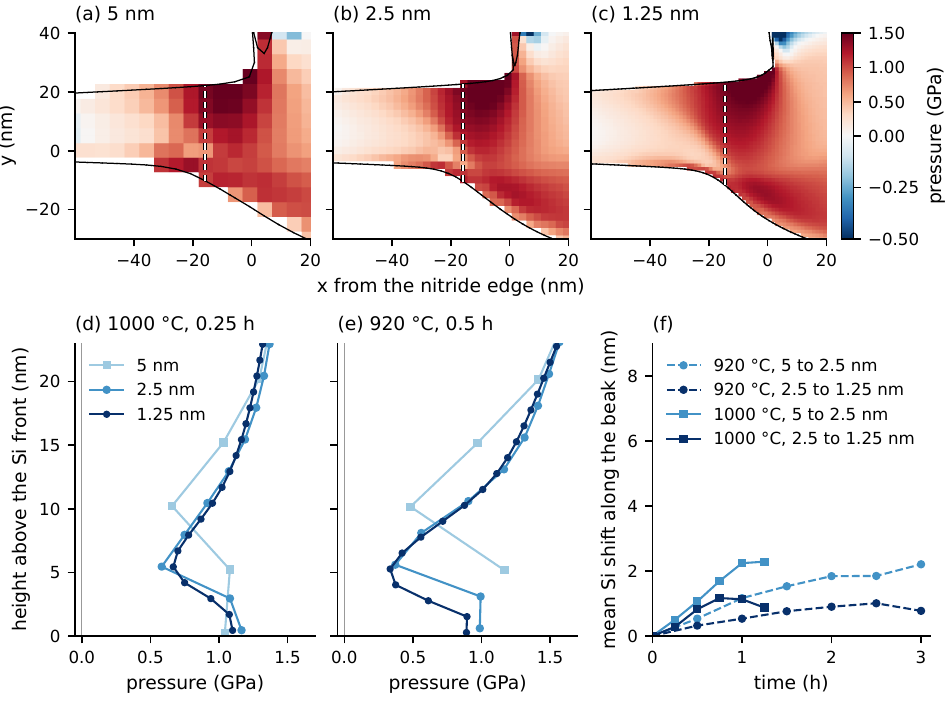}
  \caption{Grid dependence of the LOCOS runs of Section~\ref{sec:locos}. (a)
  to (c) Pressure near the nitride edge at 1000\,\textdegree C in the time
  step ending at 0.25\,h,
  with the interfaces in black and the columns of (d) dashed in white. (d), (e)
  Pressure across the oxide in the columns 15\,nm and 10\,nm inside the nitride
  edge. (f) Mean downward shift of the Si interface along the beak from each
  grid to the next finer one.}
  \label{fig:convergence}
\end{figure}

The LOCOS runs of Section~\ref{sec:locos} on the 2.5\,nm grid are repeated
on coarser and finer grids. At 920\,\textdegree C, the runs on grids of
5\,nm and 1.25\,nm oxidize for 6.5\,h and 3\,h. At 1000\,\textdegree C,
the runs on grids of 5\,nm, 1.25\,nm, and 0.625\,nm oxidize for 3\,h,
1.25\,h, and 0.5\,h.
Along the beak, each refinement moves the Si interface down
(Fig.~\ref{fig:convergence}f), at a convergence order of 1.5 at
920\,\textdegree C and 1.4 at 1000\,\textdegree C, and the last refinement,
from 1.25\,nm to 0.625\,nm, moves it by less than 0.1\,nm. After 3\,h and
1.25\,h, the 2.5\,nm and 1.25\,nm runs differ by at most 1.7\,nm along the
beak, far less than the deviation of the computed interface from the
measured points.

The differences along the beak build up in the first hour at 1000\,\textdegree C and in the
first 3\,h at 920\,\textdegree C, until the oxide 10\,nm inside the nitride edge is about 150\,nm
and 175\,nm thick. Where the Si front bends down under the nitride
edge at the start of the beak, the Si surface is convex, and as on the convex
cylinders of Section~\ref{sec:kao}, the oxide close to it is less
compressed. In a layer from about 2\,nm to 9\,nm above the Si front, the
pressure lies well below its value further up
(Fig.~\ref{fig:convergence}a to Fig.~\ref{fig:convergence}e). Through the
pressure dependence of Eq.~\eqref{eq:dlaw}, the lowest 9\,nm
of the columns of Fig.~\ref{fig:convergence}d and Fig.~\ref{fig:convergence}e
carry 46\,\% to 72\,\% of the integral of the diffusivity across the oxide on
the 2.5\,nm and 1.25\,nm grids. This integral sets the lateral oxidant
flow. The layer contains one grid point on the 5\,nm grid, two to three on the
2.5\,nm grid, and five to six on the 1.25\,nm grid. A finer grid thus resolves
the layer better and lets more oxidant pass the nitride edge.

The field oxide converges more slowly than the beak, at an order of 0.5 to 0.9
over the first 0.5\,h at 1000\,\textdegree C, where each refinement thins it
by at most 1.3\,\%. The growing beak keeps the field oxide slightly
compressed, and with each refinement, the pressure factor of the diffusivity
in Eq.~\eqref{eq:dlaw}, averaged over the field oxide, falls
(Section~\ref{S-sec:comparisons} of the supplementary material).

\section{Discussion}
\label{sec:discussion}

\subsection{Physical interpretation}
\label{sec:interpretation}

The calibration of Section~\ref{sec:kao} determines the two activation
volumes separately because the two stress laws act on different surfaces of
the cylinders. On a convex cylinder, the new oxide stretches the
older oxide around it along the circumference, and the oxide is in tension,
except next to the Si interface of cylinders below about 0.4\,$\upmu$m
radius, where the shear-thinning oxide becomes compressed as it thickens. In
the 1-D model of Section~\ref{sec:kao}, the diffusion law therefore changes
the normalized thickness on convex surfaces by at most 0.03. The retardation
there comes from the reaction law, through the compressive normal stress at
the interface. Without it, the normalized thickness would be 0.13 higher in
steam and 0.06 higher in dry oxygen on average, and up to 0.27 higher on the
smallest cylinders. On a concave surface, the whole oxide is compressed, and
the retardation comes from the diffusion law. Without it, the normalized
thickness would be 0.24 higher in steam and 0.36 higher in dry oxygen on
average. The normal
stress at the interface lowers the reaction rate there by 8\,\% to 11\,\% on
average, and the reaction law changes the thickness by less than 0.02. The convex points
therefore determine $V_k$, and the concave points determine $V_D$. The
calibrated $V_D$ is smaller in dry oxygen than in steam and offsets the higher
pressure in the more viscous dry oxide, so the two values of $V_D$ are tied to
the viscosity laws of Table~\ref{tab:params} (Section~\ref{S-sec:kaofit} of
the supplementary material).

In the LOCOS structures of Section~\ref{sec:locos}, the oxide is compressed
along the beak and also in the field. The effective diffusivity across the
oxide is the harmonic mean of $D$ over its thickness. At the centre of the
field, it stays between 0.45 and 0.64 of its stress-free value at
920\,\textdegree C and between 0.67 and 0.75 at 1000\,\textdegree C after
the first hour, as in the narrow windows of Section~\ref{sec:corner}. The
diffusion law thus lowers the oxidant supply over most of the profile, and
$V_D$ moves the whole interface. Lowering the wet $V_D$ from 42\,\AA$^3$ to
27.5\,\AA$^3$ raises the rms deviation of the wet holes in the 2-D runs
from 0.037 to 0.084. In both LOCOS structures, it places the computed
interface 17\,nm to 36\,nm deeper under the nitride, along the beak, and in
the field. The rms deviation of the interface from the measured points then
rises from 20\,nm and 14\,nm to 43\,nm and 31\,nm.

The nitride determines where the beak forms and how far the oxidation
reaches under it. Its edge sets the position of the beak, and a thicker nitride compresses the oxide at its
edge more while that oxide is thin. In the experiments, the top of the nitride
oxidizes and the nitride thins from 0.12\,$\upmu$m to about 0.05\,$\upmu$m to
0.06\,$\upmu$m, which the model does not describe. At 920\,\textdegree C, in
the time steps ending at 0.5\,h and 1\,h, the effective diffusivity across
the oxide at the nitride edge is 0.03 and 0.05 of its stress-free value under
the 0.12\,$\upmu$m nitride. Under a 0.06\,$\upmu$m nitride, it is 0.05 and
0.48, and with the thicker
nitride, the computed interface ends 50\,nm higher under the nitride and
44\,nm higher along the beak. Depending on the nitride
thickness, the computed interface under the nitride thus shifts by more than the remaining
deviation from the measured points. Senez et al.~\cite{Senez2000} give a nitride line 1\,$\upmu$m long for both
structures, and the runs use this value. In the runs, the computed interface
falls most steeply at the end of the lifted nitride, 0.480\,$\upmu$m and
0.443\,$\upmu$m from the line centre at 920\,\textdegree C and
1000\,\textdegree C. In Fig.~\ref{fig:locos}, the measured
interface falls most steeply at 0.575\,$\upmu$m and 0.525\,$\upmu$m, beyond
the 0.5\,$\upmu$m edge of the stated line, and the nitride in the SEM images
of Senez et al.~\cite{Senez2000} ends near these points. Part of the deviation thus comes from a nitride line that
ends beyond its stated edge.

\subsection{Comparison with prior work}
\label{sec:priorwork}

The stress-dependent model of SUPREM-IV.GS~\cite{Suprem4} has default
parameters fitted to the cylinders of Kao et al. Its reaction rate depends on
the normal and the tangential stress at the interface, and its diffusivity
rises under tension up to a set limit and follows Eq.~\eqref{eq:dlaw} when
this limit equals the stress-free value. In the model described here, the
oxide is modelled as a Maxwell fluid, which carries less stress than a viscous
oxide with the same parameters where the relaxation time $\eta_0/G$ is
comparable to or longer than the oxidation time. For the dry holes at
900\,\textdegree C and 1000\,\textdegree C, the computed normalized thickness
therefore lies up to 0.25 higher than with a viscous oxide and closer to the
measured one (Section~\ref{S-sec:kaofit} of the supplementary material). In
the elastic test of Section~\ref{sec:verification}, the Maxwell nitride of
the model bends as the elastic beam with which Chin et al.~\cite{Chin1983}
modelled the mask.

The model of Senez et al.~\cite{Senez1996} shares the Maxwell oxide and
nitride, the Eyring viscosity, and the compression-only stress laws with the
model described here and in addition models the silicon as elastic. For wet
oxide, they used $V_k = 15$\,\AA$^3$ and $V_D$ close to
75\,\AA$^3$~\cite{Senez1994,Senez1996}. Sutardja and
Oldham~\cite{Sutardja1989} fitted the cylinders with similar values, $V_k$
close to 12.5\,\AA$^3$ and $V_D$ close to 75\,\AA$^3$ for wet oxide, and
with a viscosity, its activation volume, and an upper limit of the
diffusivity under tension chosen for each temperature. In the model described
here, the activation volumes come from the cylinders alone and are
independent of temperature, with the smaller values of 10\,\AA$^3$ for $V_k$
and 42\,\AA$^3$ for the wet $V_D$. Together with one Arrhenius law of the
viscosity for each ambient, they describe the cylinders from
800\,\textdegree C to 1200\,\textdegree C. The plain LOCOS structures of
Section~\ref{sec:locos} lie outside the calibrated range of the model of
Senez, Hoffmann, and Tixier~\cite{Senez2000}. On these structures, its
simulations deviate from the measured interface by 33\,nm and 18\,nm rms, and
those of the model described here by 20\,nm and 14\,nm.

Suvorov et al.~\cite{Suvorov2006} solved the motion of oxide and nitride as
Stokes flow with viscosities independent of stress, and their 3-D examples of
a trench, a LOCOS structure, and a polysilicon reoxidation showed the
computed pressure. In the model of Hollauer et al.~\cite{Hollauer2005}, the
diffusivity and the reaction rate in the reaction layer decrease with the
hydrostatic pressure, and both of their papers~\cite{Hollauer2003,Hollauer2005}
showed the method on silicon blocks under a nitride mask. The model
implemented in ViennaPS, in contrast, keeps the Si front as a sharp level
set, at which the oxidant reacts, and varies only the viscosity of the new
oxide over the conversion zone of Section~\ref{sec:oxide}. It applies the
reaction law to the normal stress at this front, as Kao et al.\
did~\cite{Kao1988}. On the level-set grid, it couples the stress to the
kinetics and the viscosity and includes permeable films, and its results are
verified against exact solutions and compared with measurements
(Section~\ref{sec:vv}).

To the author's knowledge, the model described here is the first open-source
model of stress-coupled thermal oxidation in 3-D. In 3-D as in 2-D
(Section~\ref{S-sec:comparisons} of the supplementary material), it computes
the oxidation under masks beyond the nitride of plain LOCOS, such as the
permeable, elastic Al$_2$O$_3$ film of Section~\ref{sec:drob}.

\section{Conclusion}
\label{sec:conclusion}

The oxidation model of ViennaPS, with its solvers in ViennaLS, is to the
author's knowledge the first open-source model of stress-coupled thermal
oxidation of silicon in 3-D. It computes the oxidation in 2-D and 3-D on the
Cartesian grid of the level sets, so an oxidation step follows etching and
deposition steps on the same structure without a volume mesh. In each time
step, the oxidant diffusion is solved together with the flow of a Maxwell
oxide with Eyring viscosity and the deformation of a Si$_3$N$_4$ mask or a
permeable film. Compressive stress from this solve lowers the reaction rate
at the Si/SiO$_2$ interface and the oxidant diffusivity. Each part of the
model is verified against exact solutions, and planar runs follow the growth
laws of Deal and Grove and of Massoud et al.\ within 0.5\,\%.

The stress laws, with activation volumes independent of temperature, are
calibrated on silicon cylinders and holes that Kao et al.\ oxidized in steam
and dry oxygen at 800\,\textdegree C to 1200\,\textdegree C. The convex
surfaces determine the activation volume of the reaction law and the concave
surfaces that of the diffusivity law, and the 2-D runs reproduce the 101
measured normalized thicknesses with an rms deviation of 0.046. With no
parameter calibrated on LOCOS, the computed
Si/SiO$_2$ interface lies 20\,nm and 14\,nm rms from two measured LOCOS
cross-sections, against 33\,nm and 18\,nm for a model calibrated on other LOCOS
structures. The stress laws calibrated on the cylinders thus also describe
the bird's beak.

With rate constants and a film permeability set for the experiment, the
model also gives the oxide thickness of LOCOS with the permeable ALD
Al$_2$O$_3$ mask of Drob et al. The computed oxide is 152\,nm thick in the
open region against 149\,nm in the SEM image and 15.4\,nm thick under the
mask, as measured. At
the corner of a nitride island, the oxidant reaches
the silicon under the nitride from two sides. The oxide on the diagonal
10\,nm inside both edges is 113\,nm thick against 80\,nm at the same distance
inside a straight edge, and it has lifted the nitride about 1.6 times as
high. Midway between two islands 0.5\,$\upmu$m apart, the compressed field
oxide has a lower diffusivity and grows 5.5\,\% thinner than a planar oxide, a
thinning that has been measured in narrow LOCOS windows with thicker field
oxides.

With the adaptive time step, which follows the computed interface speeds,
the number of time steps falls by a factor of 1.6 to 4.8 relative to runs
with a step bounded by the growth speed at zero oxide thickness. The
Si/SiO$_2$ interfaces of the two kinds of run differ by at most 0.34\,nm after
oxidation. The first
0.05\,h of the 3-D corner on 850\,000 grid points are computed in 47\,min
with the diffusion and the 3-D mechanics solved on the GPU of a desktop PC.
With all solves on eight cores of a cluster node, they take 86\,min. The gain of
the GPU grows with the size of the mechanics system, and the GPU runs take
the same time steps and viscosity iterations as the CPU runs.

\section*{Code availability}

The oxidation model is part of ViennaPS~\cite{ViennaPS}
(\url{https://github.com/ViennaTools/ViennaPS}), and its solvers are part of
ViennaLS~\cite{ViennaLS} (\url{https://github.com/ViennaTools/ViennaLS}).
Both are free software under the GNU General Public License, version~3. The
simulations of this article use ViennaPS~4.8.0 and ViennaLS~5.11.0.

\section*{Data availability}

The configuration files and drivers of the simulations shown in the figures
are archived at TU Wien Research Data
(\url{https://doi.org/10.48436/g8x5x-v7g76})~\cite{FilipovicData2026}.

\section*{CRediT authorship contribution statement}

\textbf{Lado Filipovic:} Conceptualization, Methodology, Software,
Validation, Formal analysis, Investigation, Visualization, Writing (original
draft), Writing (review and editing), Funding acquisition.

\section*{Declaration of competing interest}

The author declares no known competing financial interests or personal
relationships that could have appeared to influence the work reported in this
paper.

\section*{Funding}

This work
was supported by the Christian Doppler Research Association, the Austrian
Federal Ministry of Labour and Economy, and the National Foundation for
Research, Technology and Development. The funding sources had no involvement
in the study design, in the collection, analysis, and interpretation of the
data, in the writing of the article, or in the decision to submit it for
publication.

\section*{Declaration of generative AI and AI-assisted technologies in the manuscript preparation process}

During the preparation of this work, the author used Claude (Anthropic) to
assist with drafting and language editing of the manuscript and with the
development of code. After using this tool, the author reviewed and edited the
content as needed and takes full responsibility for the content of the published
article.

\section*{Acknowledgements}

The author thanks St\'ephane Calvez (LAAS-CNRS) for providing the raw SEM
image of Drob et al.~\cite{Drob2025}.
Financial
support by the Federal Ministry of Labour and Economy, the National Foundation
for Research, Technology and Development, and the Christian Doppler Research
Association is gratefully acknowledged. The author acknowledges TU Wien
Bibliothek for financial support through its Open Access Funding Programme.

\clearpage
\setcounter{section}{0}
\setcounter{equation}{0}
\setcounter{figure}{0}
\setcounter{table}{0}
\renewcommand{\thesection}{S\arabic{section}}
\renewcommand{\theequation}{S\arabic{equation}}
\renewcommand{\thefigure}{S\arabic{figure}}
\renewcommand{\thetable}{S\arabic{table}}
\def\theHsection{S\arabic{section}}
\def\theHequation{S\arabic{equation}}
\def\theHfigure{S\arabic{figure}}
\def\theHtable{S\arabic{table}}

\begin{center}
  {\Large Supplementary material\par}
  \vspace{1ex}
  {\Large A Three-Dimensional Level-Set Framework for Stress-Coupled Thermal
  Oxidation of Silicon\par}
  \vspace{3ex}
  {\large Lado Filipovic\par}
  \vspace{1ex}
  {\small CDL for Multi-Scale Process Modeling of Semiconductor Devices and
  Sensors, Institute for Microelectronics, TU Wien, Gu\ss{}hausstra\ss{}e
  27-29, 1040 Vienna, Austria\par}
\end{center}

\vspace{3ex}

Equations, tables, figures, and sections without the prefix S are those of the
article.

\section{Deal-Grove parameter extraction}
\label{S-app:dealgrove}

In a planar oxide of thickness $X$, the steady oxidant flux $F$ is the same
at the surface to the gas, across the oxide, and at the Si/SiO$_2$ interface,
\begin{equation}
  F = h\,(C^* - C_\mathrm{o}) = \frac{D}{X}\,(C_\mathrm{o} - C_\mathrm{i})
    = k_\mathrm{s}\,C_\mathrm{i},
  \label{S-eq:fluxseries}
\end{equation}
where $C_\mathrm{o}$ is the concentration at the oxide surface
(Eq.~(\ref{eq:diffusion}) to Eq.~(\ref{eq:bcreaction})). Eliminating
$C_\mathrm{o}$ and $C_\mathrm{i}$ gives
$F = C^*/(1/h + X/D + 1/k_\mathrm{s})$. The oxide volume grows by $F/N$ per
unit time and interface area, so $\mathrm{d}X/\mathrm{d}t = F/N$, which is
Eq.~(\ref{eq:dealgrove}), and from the native oxide $x_\mathrm{n}$, this
law integrates to Eq.~(\ref{eq:startup}).

The diffusion problem of Eq.~(\ref{eq:diffusion}) to
Eq.~(\ref{eq:bczero}) is
linear in $C$, and the growth rate $k_\mathrm{s}C_\mathrm{i}/N$ depends on
$D$, $k_\mathrm{s}$, and $h$ only through the products $DC^*/N$,
$k_\mathrm{s}C^*/N$, and $hC^*/N$. The model therefore sets $C^* = N = 1$, so
that $C$ is the oxidant concentration in units of $C^*$, and $D$,
$k_\mathrm{s}$, and $h$ stand for these products. Lengths are measured
in $\upmu$m and times in hours, as for the rate constants in
Table~\ref{tab:params}, so $D$ is given in $\upmu$m$^2$/h and
$k_\mathrm{s}$ and
$h$ in $\upmu$m/h. Equation~(\ref{eq:dealgrove}) then gives
\begin{equation}
  D = \frac{B}{2}, \qquad k_\mathrm{s} = \frac{B}{A},
  \label{S-eq:dkfromb}
\end{equation}
where the second relation holds for $h \gg k_\mathrm{s}$. The model uses these
values with the finite $h$ of Table~\ref{tab:params}, which adds $B/h$
to $A$ and lowers the computed oxide thickness by less than 1\,\% in all runs
of Section~\ref{sec:vv}. The stress laws of Eq.~(\ref{eq:klaw}) and Eq.~(\ref{eq:dlaw})
and the
permeability ratio $\gamma$ of a film scale $D$ and $k_\mathrm{s}$ by
dimensionless factors and apply unchanged in these units.

A permeable film of thickness $e_\mathrm{c}$ on a planar oxide, part of the
diffusion domain with the diffusivity $D/\gamma$, adds
$\gamma e_\mathrm{c}/D$ to the sum $1/h + X/D + 1/k_\mathrm{s}$. The oxide
under the film therefore grows by Eq.~(\ref{eq:startup}) with
$A_\mathrm{c} = A + 2\gamma e_\mathrm{c}$ in place of $A$. An oxide
thickness $X_\mathrm{f}$ measured under the film after the time $t$, grown
from the native oxide $x_\mathrm{n}$ with the rate constants $B$ and $A$ of
the run, then gives
\begin{equation}
  A_\mathrm{c} = \frac{Bt - (X_\mathrm{f}^2 - x_\mathrm{n}^2)}
    {X_\mathrm{f} - x_\mathrm{n}}, \qquad
  \gamma = \frac{A_\mathrm{c} - A}{2e_\mathrm{c}}.
  \label{S-eq:gammafit}
\end{equation}
For the film of Section~\ref{sec:drob}, with $B = 0.0118\,\upmu$m$^2$/h,
$A = 2D/k_\mathrm{s} + B/h = 0.0741\,\upmu$m, $x_\mathrm{n} = 1.8$\,nm,
$e_\mathrm{c} = 11.5$\,nm, and $X_\mathrm{f} = 15.4$\,nm after 3\,h,
Eq.~\eqref{S-eq:gammafit} gives $A_\mathrm{c} = 2.586\,\upmu$m and
$\gamma = 109$.

\section{Discretization stencils}
\label{S-app:stencils}

\begin{figure}[!htbp]
  \centering
  \includegraphics{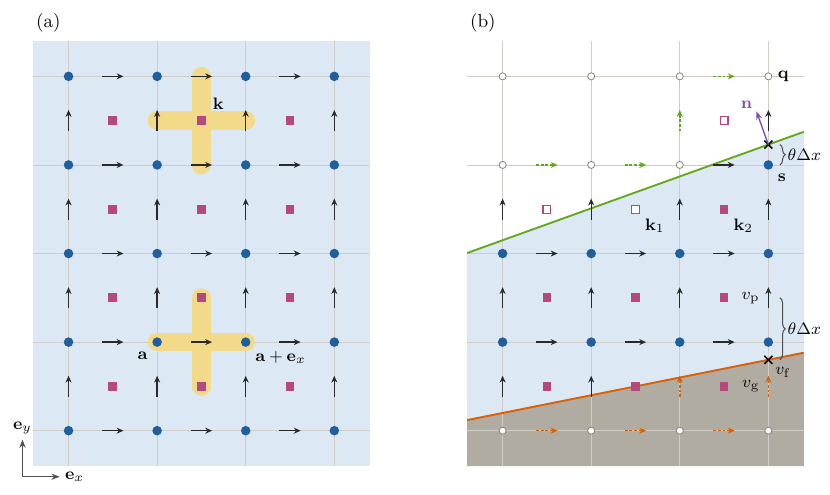}
  \caption{Staggered grid of the mechanics solver. (a) Grid points (circles),
  faces (arrows), and corners (squares) in the oxide, with the stencils
  (shaded) of the $x$-momentum row of the face between $\mathbf{a}$ and
  $\mathbf{a} + \mathbf{e}_x$, Eq.~\eqref{S-eq:macmomentum}, and of the shear
  rate at the corner $\mathbf{k}$, Eq.~\eqref{S-eq:macrates}. (b) The grid at a
  planar Si/SiO$_2$ interface (orange) and oxide surface (green), with oxide
  points filled, silicon and gas points open, unknowns as solid and ghosts as
  dashed arrows. The corner $\mathbf{k}_1$ lies on the surface, as do all
corners drawn as open squares, and the shear stress at $\mathbf{k}_2$ follows
Eq.~\eqref{S-eq:macoxide}.}
  \label{S-fig:stencils}
\end{figure}

The mechanics solver of Section~\ref{sec:mechsolver} works on the grid
points $\mathbf{a}\,\Delta x$, with integer index vectors $\mathbf{a}$ and
the unit vectors $\mathbf{e}_d$ of the grid axes. The velocity component
$v_d$ is defined on the face $\mathbf{a} + \tfrac{1}{2}\mathbf{e}_d$ between
the
grid points $\mathbf{a}$ and $\mathbf{a} + \mathbf{e}_d$, and the shear
stress $\sigma_{ce}$, $c \ne e$, on the corner
$\mathbf{k} = \mathbf{a} + \tfrac{1}{2}(\mathbf{e}_c + \mathbf{e}_e)$, which
has the four grid points $\mathbf{a}$, $\mathbf{a} + \mathbf{e}_c$,
$\mathbf{a} + \mathbf{e}_e$, and $\mathbf{a} + \mathbf{e}_c + \mathbf{e}_e$
(Fig.~\ref{S-fig:stencils}a). The normal strain rates at the grid points and the shear rates at the
corners are
\begin{equation}
  \begin{split}
  \dot\varepsilon_{dd}[\mathbf{a}]
  &= \frac{v_d[\mathbf{a} + \tfrac{1}{2}\mathbf{e}_d]
        - v_d[\mathbf{a} - \tfrac{1}{2}\mathbf{e}_d]}{\Delta x},\\
  \dot\gamma_{ce}[\mathbf{k}]
  &= \frac{v_c[\mathbf{k} + \tfrac{1}{2}\mathbf{e}_e]
        - v_c[\mathbf{k} - \tfrac{1}{2}\mathbf{e}_e]
        + v_e[\mathbf{k} + \tfrac{1}{2}\mathbf{e}_c]
        - v_e[\mathbf{k} - \tfrac{1}{2}\mathbf{e}_c]}{\Delta x}.
  \end{split}
  \label{S-eq:macrates}
\end{equation}
In the oxide, the stresses of Eq.~(\ref{eq:maxwellstep}) are
\begin{equation}
  \sigma_{dd}[\mathbf{a}] = -P[\mathbf{a}]
    + 2\eta^*[\mathbf{a}]\,\dot\varepsilon_{dd}[\mathbf{a}]
    + \xi[\mathbf{a}]\,s^0_{dd}[\mathbf{a}], \qquad
  \sigma_{ce}[\mathbf{k}] = \eta^*[\mathbf{k}]\,\dot\gamma_{ce}[\mathbf{k}]
    + \xi[\mathbf{k}]\,s^0_{ce}[\mathbf{k}],
  \label{S-eq:macoxide}
\end{equation}
with $\eta^* = (1 - \xi)\,\eta$, $\xi = \exp(-G\,\Delta t/\eta)$, and the
Eyring viscosity $\eta$ of each grid point and corner, where $s^0$ is the
deviatoric stress at the start of the step. In the nitride, the normal
stresses are
\begin{equation}
  \sigma_{dd}[\mathbf{a}]
  = 2\eta_\mathrm{N}^*\,\dot\varepsilon_{dd}[\mathbf{a}]
  + \Big(K\Delta t - \tfrac{2}{3}\eta_\mathrm{N}^*\Big)
    \sum_c \dot\varepsilon_{cc}[\mathbf{a}]
  + \sigma^0_\mathrm{m}[\mathbf{a}] + \xi_\mathrm{N}\,s^0_{dd}[\mathbf{a}],
  \label{S-eq:macnitride}
\end{equation}
with $\eta_\mathrm{N}^* = (1 - \xi_\mathrm{N})\,\eta_\mathrm{N}$, and the
shear stresses follow Eq.~\eqref{S-eq:macoxide} with $\eta_\mathrm{N}^*$ and
$\xi_\mathrm{N}$, which for an elastic film are $\xi_\mathrm{N} = 1$ and
$\eta_\mathrm{N}^* = \mu\,\Delta t$. At a corner with grid points of both
materials, $\eta^*[\mathbf{k}]$ is the harmonic mean over its grid points
in oxide and nitride, and the memory term is that of the material with more
grid points at the corner. The momentum equation, one row per unknown face,
and the continuity equation, one row per grid point of the oxide, read
\begin{align}
  &\frac{\sigma_{dd}[\mathbf{a} + \mathbf{e}_d] - \sigma_{dd}[\mathbf{a}]}
    {\Delta x}
  + \sum_{e \ne d}
    \frac{\sigma_{de}[\mathbf{a} + \tfrac{1}{2}\mathbf{e}_d
                     + \tfrac{1}{2}\mathbf{e}_e]
        - \sigma_{de}[\mathbf{a} + \tfrac{1}{2}\mathbf{e}_d
                     - \tfrac{1}{2}\mathbf{e}_e]}{\Delta x} = 0,
  \label{S-eq:macmomentum}\\
  &\sum_d \dot\varepsilon_{dd}[\mathbf{a}] = 0.
  \label{S-eq:maccontinuity}
\end{align}

The level sets close these stencils (Fig.~\ref{S-fig:stencils}b). With $\varphi_\mathrm{Si}$ taken
positive on the oxide side, a face whose midpoint has
$\varphi_\mathrm{Si} < 0$, the mean over its two grid points, lies in the
silicon and is a ghost. In each difference of Eq.~\eqref{S-eq:macrates}, its
value is extrapolated from the other face of the difference, its partner, and
the
front velocity $v_\mathrm{f} = (\alpha - 1)\,v_\mathrm{Si}\,n_d$ at the
crossing between them,
\begin{equation}
  v_\mathrm{g} = \Big(1 - \frac{1}{\theta}\Big)\,v_\mathrm{p}
    + \frac{v_\mathrm{f}}{\theta}, \qquad
  \theta = \frac{\varphi_\mathrm{p}}{\varphi_\mathrm{p} - \varphi_\mathrm{g}},
  \qquad 0.2 \le \theta \le 1.
  \label{S-eq:macghost}
\end{equation}
Here, $v_\mathrm{p}$ is the velocity of the partner, and $\varphi_\mathrm{p}$ and
$\varphi_\mathrm{g}$ are the values of $\varphi_\mathrm{Si}$ at the midpoints
of partner and ghost. For a mask on bare silicon, $v_\mathrm{f} = 0$. Where
a face between a solid grid point and a silicon
grid point is an unknown, the normal stress at the silicon point follows
Eq.~\eqref{S-eq:macoxide} or Eq.~\eqref{S-eq:macnitride}. It is evaluated with
the pressure and the coefficients of the solid point and with the ghost faces
around the silicon point. The normal stress at a gas grid point $\mathbf{q}$ next to a solid grid
point $\mathbf{s}$ is
\begin{equation}
  \sigma_{dd}[\mathbf{q}] = \Big(1 - \frac{1}{\theta}\Big)\,
    \sigma_{dd}[\mathbf{s}]
    + \frac{1}{\theta}\,
    (\mathbf{P}\boldsymbol{\sigma}[\mathbf{s}]\mathbf{P})_{dd}, \qquad
  \mathbf{P} = \mathbf{I} - \mathbf{n}\mathbf{n}^\mathsf{T},
  \label{S-eq:macfree}
\end{equation}
where $\theta$, at least $10^{-3}$, is the distance of
Eq.~(\ref{eq:crossing}) from $\mathbf{s}$ to the surface in units of
$\Delta x$. The surface normal $\mathbf{n}$ is computed from the level set
of the material at the crossing. The stress $\boldsymbol{\sigma}[\mathbf{s}]$
has
the normal components of Eq.~\eqref{S-eq:macoxide} or Eq.~\eqref{S-eq:macnitride},
and its shear components are the means over the corners around $\mathbf{s}$
that do not lie on the surface. A corner with two or more gas points lies on
the surface and carries
\begin{equation}
  \sigma_{ce}[\mathbf{k}]
  = 10^{-6}\,\eta^*[\mathbf{k}]\,\dot\gamma_{ce}[\mathbf{k}]
  + \big\langle(\mathbf{P}\boldsymbol{\sigma}[\mathbf{q}]
    \mathbf{P})_{ce}\big\rangle,
  \label{S-eq:maccorner}
\end{equation}
where the brackets denote the average over its solid grid points $\mathbf{q}$,
and $\mathbf{n}$ is computed from the level set at the corner. In the shear
rate
of this corner, the velocity of a gas face is set to that of its partner, and
at a corner with only one gas point, the shear stress follows
Eq.~\eqref{S-eq:macoxide}. A mirror plane passes through the
outermost grid
points. Faces and corners beyond it are set to the values of their mirror
images, with the opposite sign for the velocity component normal to the
plane and for the shear stresses that contain this direction. Where neither
the gas nor a mask touches the oxide, the boundary conditions determine its
pressure only up to a constant, and the pressure is fixed at one grid point.

The level sets advance by forward Euler steps,
$\varphi^{n+1}[\mathbf{a}] = \varphi^{n}[\mathbf{a}] - \Delta t\,H[\mathbf{a}]$,
with the first-order Engquist-Osher discretization $H$ of
$V_n|\nabla\varphi|$~\cite{Engquist1981}. With the one-sided differences
$D_i^\pm\varphi = \pm(\varphi[\mathbf{a} \pm \mathbf{e}_i]
- \varphi[\mathbf{a}])/\Delta x$, a normal speed $V_n > 0$ gives
\begin{equation}
  H = V_n\Big[\sum_i \max(D_i^-\varphi, 0)^2
    + \min(D_i^+\varphi, 0)^2\Big]^{1/2},
  \label{S-eq:eoscalar}
\end{equation}
and $V_n < 0$ the same with $\max$ and $\min$ exchanged. A velocity
$\mathbf{v}$, with $V_n|\nabla\varphi| = \mathbf{v}\cdot\nabla\varphi$, is
differenced upwind along each axis,
\begin{equation}
  H = \sum_i \big[\max(v_i, 0)\,D_i^-\varphi
    + \min(v_i, 0)\,D_i^+\varphi\big].
  \label{S-eq:eovector}
\end{equation}
The Si/SiO$_2$ interface moves with the normal speed of its closest point on
the front (Section~\ref{sec:levelset}), and the surfaces of oxide and mask
with the velocity of their material (Section~\ref{sec:mechsolver}).

\section{Grid coarsening}
\label{S-sec:coarsening}

\begin{figure}[!htbp]
  \centering
  \includegraphics[width=\textwidth]{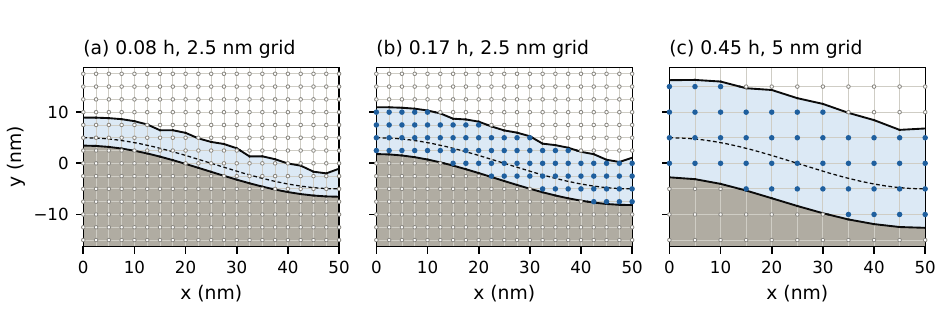}
  \caption{Grid points over a run from bare silicon, (a) in the start-up, (b)
  on the fine grid, and (c) on the coarse grid, with silicon (grey), oxide
  (light blue), the initial Si surface (dashed), and the grid points of the
  field solves (filled).}
  \label{S-fig:grid}
\end{figure}

Figure~\ref{S-fig:grid} shows the grid points over a run from bare silicon in
dry oxygen at 1000\,\textdegree C, on the Si surface $y =
5\,\mathrm{nm}\,\cos(\pi x/50\,\mathrm{nm})$ between two mirror planes, with a
grid spacing of 2.5\,nm that is coarsened to 5\,nm
(Section~\ref{sec:timestep}). While the oxide spans fewer than three cells,
no field is solved, and every point of the surface grows oxide by the
one-dimensional law of Eq.~(\ref{eq:startup}) (Fig.~\ref{S-fig:grid}a). Once
the oxide on the slowest face spans three cells, after 0.13\,h, the oxidant
concentration, the pressure, and the velocities are solved on the grid points
inside the oxide (Fig.~\ref{S-fig:grid}b).

The thickness of the oxide is measured along the vertical grid lines. On each
of them, the heights of the Si/SiO$_2$ interface and of the oxide surface
follow from the level-set values at the defined grid points nearest to the two
zero level sets, and the thinnest oxide is the smallest positive difference of
these heights. Once it reaches twice the coarse spacing, every level set is
reduced to a surface mesh of its zero level set, from which a level set on the
coarse grid is built over the same domain and with the same boundary
conditions. The level sets of mask and oxide are then filled as after every
advection (Section~\ref{sec:solvegrid}), and their point data are carried
to the coarse grid. Each coarse grid point takes the values of the fine grid
point at the same position, since the coarse spacing is a multiple of the fine
one. The deviatoric stress history of the oxide, the stress of the mask,
the oxidant concentration, and the pressure thus continue on the coarse grid. A
grid point of the oxide without a value on the fine grid starts without stress
history, and one of the mask takes the mean of the stresses of its neighbours.
The shear stresses on the cell corners (Section~\ref{S-app:stencils}) start from
the mean of the shear stresses at the grid points around each corner, as for
any corner without a stored value. The reference shape
$\varphi_{\mathrm{N},0}$ and the displacement $\mathbf{u}$ of the mask
(Section~\ref{sec:levelset}) start anew on the coarse grid. The first step
on the coarse grid has the length that the fine grid allowed, and the
following steps can grow by up to a factor of two each to the CFL step of the
coarse grid (Section~\ref{sec:timestep}). In the run of
Fig.~\ref{S-fig:grid}, the grid is coarsened after 0.22\,h, when the thinnest
oxide is 10.3\,nm thick (Fig.~\ref{S-fig:grid}c).

\section{Verification}
\label{S-sec:verification}

Table~\ref{S-tab:verification} lists the tests of the model against exact
solutions, summarized in Section~\ref{sec:verification}, a comparison of
the 3-D with the 2-D implementation, and the comparisons between runs quoted
in Section~\ref{sec:adaptive} to Section~\ref{sec:convergence}, each
with its largest deviation. Section~\ref{S-sec:comparisons} describes the
comparisons between runs.

\begin{table}[!htbp]
  \centering
  \caption{Tests of the model against exact solutions and comparisons between
  runs, with the largest deviation of each.}
  \label{S-tab:verification}
  \small
  \begin{tabular}{@{}>{\raggedright\arraybackslash}p{1.6cm}
                    >{\raggedright\arraybackslash}p{5.4cm}
                    >{\raggedright\arraybackslash}p{3.0cm}
                    >{\raggedright\arraybackslash}p{4.7cm}@{}}
    \toprule
    & Test & Compared with & Largest deviation\\
    \midrule
    Diffusion & Front speed of flat films 5\,nm to 31\,nm thick &
      Eq.~(\ref{eq:dealgrove}), Eq.~(\ref{eq:massoud}) &
      Relative $3\times10^{-7}$\\
    & Thickness in Eq.~(\ref{eq:thinfactor}) for flat films between grid
      lines, under a mask, and tilted & Film thickness & Round-off\\
    & Step limit of Eq.~(\ref{eq:thinstep}) for a planar film &
      Closed form & Relative $10^{-6}$\\
    & Front speed on a Si cylinder in dry oxygen at four angles, 10\,nm grid &
      Steady radial diffusion & 0.05\,\%\\
    & Strip with its centre on a mirror plane & Full strip &
      Relative $10^{-4}$\\
    & Oxidant decay length under an impermeable mask, 5\,nm to 1.25\,nm
      grids & Eq.~(\ref{S-eq:paddecay}) & First order, 0.70\,\% to 2.15\,\% at
      1.25\,nm (Fig.~\ref{S-fig:exact}a)\\
    \midrule
    Oxide flow & Pre-stressed film on planar Si at slopes of 0, 0.5, and 1 &
      Rest, uniform pressure & Velocity $3\times10^{-4}$ of the velocity
      scale, pressure $2\times10^{-5}\,s_0$\\
    & Film growing on a Si front tilted by 5.7\textdegree &
      Translation along the front normal & Pressure and shear stress
      3\,MPa, tangential velocity $2\times10^{-4}$ of the normal one\\
    & Pre-stressed film growing on a flat front & Pre-stress decayed by
      Eq.~(\ref{eq:maxwellstep}) in the old oxide, none in the new &
      0.2\,\% in the old oxide, 1\,\% in the new oxide\\
    & Linear viscous oxide around a Si cylinder, 10\,nm grid &
      Radial source flow & Tangential velocity 0.9\,\%, variation of the
      radial velocity 2.3\,\%\\
    \midrule
    Mask & Nitride with a uniform deviatoric pre-stress & Rest, stress
      decaying as $\exp(-\mu t/\eta_\mathrm{N})$ & Relative $10^{-6}$\\
    & Nitride with a very large viscosity & Elastic film & Round-off\\
    & Nitride edge lifted by 19 cells, nitride box turned through 0.3\,rad,
      5\,nm grid & Rigid motion & 1\,nm and 1.3\,nm\\
    & Free nitride arms, 5\,nm to 1.25\,nm grids & Eq.~(\ref{S-eq:bending}) &
      0.035\,\% (Fig.~\ref{S-fig:exact}b)\\
    \midrule
    Coupled model & Si cylinder in steam with each stress law alone,
      10\,nm grid & 1-D radial model & 0.7\,nm in the final radius\\
    & Planar growth from bare (100) Si (Section~\ref{sec:verification}) &
      Eq.~(\ref{eq:dealgrove}), Eq.~(\ref{eq:massoud}) & 0.45\,\%\\
    \midrule
    Between runs & 3-D slab with the Al$_2$O$_3$ mask and stress-independent
      kinetics (Section~\ref{S-sec:comparisons}) &
      2-D run & Interfaces 0.034\,nm, oxide pressure 0.013\,GPa and film
      stress 0.047\,GPa at 99\,\% of the grid points\\
    & Adaptive time step (Section~\ref{sec:adaptive}) & Fixed step bound &
      Interfaces 0.34\,nm\\
    & GPU solvers (Section~\ref{sec:benchmark}) & CPU run &
      Pressure 0.11\,MPa, interfaces 0.001\,nm\\
    & LOCOS run on a 0.625\,nm grid (Section~\ref{sec:convergence}) &
      1.25\,nm grid & Mean shift of the Si interface along the beak
      0.07\,nm, field oxide 0.8\,nm\\
    \bottomrule
  \end{tabular}
\end{table}

In the diffusion, the concentration across a planar oxide is linear, and the
stencil of Section~\ref{sec:diffsolver} reproduces it exactly, so the front
speed of a flat film equals that from Eq.~(\ref{eq:dealgrove}), and with
the thin-regime term that from Eq.~(\ref{eq:massoud}). For the thin-regime
term, the oxide thickness that enters Eq.~(\ref{eq:thinfactor}) is tested
on flat films between the grid lines, under a mask, and tilted to the grid,
and the step limit of Eq.~(\ref{eq:thinstep}) on a planar film. The
limiting case of Eq.~(\ref{eq:crossing}), in which the crossing coincides
with a grid point, is tested in 2-D on a Si cylinder of 0.36\,$\upmu$m radius
with 30\,nm of oxide, whose oxide surface passes through grid points of the
10\,nm grid. In dry oxidation, its computed front speed is compared with the
exact solution of steady radial diffusion through the oxide at four angles
between 0\textdegree{} and 90\textdegree. For a strip whose centre lies on a
mirror plane, the concentrations are compared with those of the full strip.

In the mechanics, a film with a uniform in-plane pre-stress $s_0$ on a planar
Si surface is in equilibrium, so its exact velocity vanishes and its exact
pressure is uniform. On surfaces with slopes of 0, 0.5, and 1 against the
grid, the computed velocity is measured against the velocity scale
$s_0\Delta x/[2(1-\xi)\eta]$, with $\xi$ from Eq.~(\ref{eq:maxwellstep}).
The test also checks that the traction at the free surface of
Section~\ref{sec:mechsolver} vanishes, while the stress along the surface
remains. A flat film growing on a Si front tilted by 5.7\textdegree{} to the
grid has to translate along the front normal without stress. When a
pre-stressed film grows on a flat front, the old oxide has to keep its
pre-stress, decayed by Eq.~(\ref{eq:maxwellstep}), and the oxide formed
during the run has to stay free of it, as the semi-Lagrangian stress transport
requires. Around a Si cylinder of 0.3\,$\upmu$m radius with isotropic kinetics
and a linear viscous oxide, the exact flow is a radial source flow with a
velocity proportional to $1/r$. On a 10\,nm grid, the computed Si/SiO$_2$
interface and oxide surface stay centred on the axis of the cylinder.

A nitride film with a uniform deviatoric pre-stress on a pad oxide has to stay
at rest while its stress relaxes as $\exp(-\mu t/\eta_\mathrm{N})$, and a
nitride with a very large viscosity has to move like the elastic film. The
nitride level set, resampled from its initial shape as in
Section~\ref{sec:levelset}, is tested on a 5\,nm grid with a nitride edge
lifted rigidly by 19 grid cells and a nitride box turned rigidly through
0.3\,rad. Both have to keep their corners and their shape.

In the test of the coupled model, a Si cylinder of 0.3\,$\upmu$m radius with
30\,nm of oxide is oxidized in steam at 1000\,\textdegree C for 0.15\,h on a
10\,nm grid. The oxide is purely viscous, with the viscosity of
Eq.~(\ref{eq:eyring}), and the test is run with each stress law alone. Its final Si radius is
compared with that of the 1-D radial model of Section~\ref{sec:kao}, which
solves the same equations in radial symmetry.

The planar runs of Fig.~\ref{fig:planar} start from bare (100) silicon
between two mirror planes 20 grid cells apart, with the native oxide and the
start-up of Section~\ref{sec:levelset}. The oxide thickness of a run is the
difference between the median heights of the oxide surface and of the
Si/SiO$_2$ interface. It is compared with reference curves that integrate
Eq.~(\ref{eq:dealgrove}), or Eq.~(\ref{eq:massoud}) for the runs with
the thin-regime term, from the 2\,nm native oxide with the rate constants of
the run and $h = 100\,\upmu$m/h. The wet runs oxidize at 900\,\textdegree C,
1000\,\textdegree C, and 1100\,\textdegree C for 5\,h, 1.6\,h, and 0.67\,h on
the 2.5\,nm grid of the LOCOS runs of Section~\ref{sec:locos} and grow
0.51\,$\upmu$m to 0.53\,$\upmu$m of oxide. At all eight outputs of each run,
they lie 0.10\,\% to 0.45\,\% above Eq.~(\ref{eq:dealgrove}), with the
largest deviation at the first output at 1100\,\textdegree C. The dry runs
oxidize at 800\,\textdegree C, 900\,\textdegree C, and 1000\,\textdegree C for
3\,h, 1\,h, and 0.2\,h on a 1\,nm grid, with and without the thin-regime term.
Without the term, they grow 6.5\,nm to 11.2\,nm of oxide and follow
Eq.~(\ref{eq:dealgrove}) within $-0.01$\,\% to $+0.21$\,\%. With the term,
they grow 10.5\,nm to 18.1\,nm and lie 0.15\,\% to 0.30\,\% above
Eq.~(\ref{eq:massoud}). The same laws, integrated from the end of the
start-up with forward Euler steps of the lengths that the run took, give the
oxide thickness of the run at every output within 0.004\,nm. These deviations
are thus the error of the time integration alone.

In the dry runs, the step limit of Eq.~(\ref{eq:thinstep}) shortens the
steps while the oxide is thin, so that the runs with the thin-regime term take
79 to 121 time steps, against 11 to 15 without it. Without the limit, the run
at 1000\,\textdegree C takes 20 steps and ends 1.6\,\% above
Eq.~(\ref{eq:massoud}).

\begin{figure}[!htbp]
  \centering
  \includegraphics[width=\textwidth]{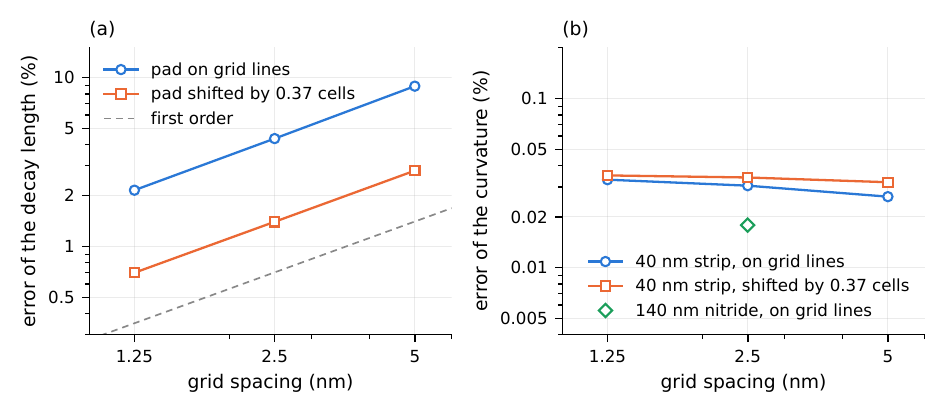}
  \caption{Exact tests against the grid spacing. (a) Relative error of the
  decay length of the oxidant under an impermeable mask,
  Eq.~(\ref{S-eq:paddecay}). (b) Relative error of the curvature of the free
  nitride arms, Eq.~(\ref{S-eq:bending}).}
  \label{S-fig:exact}
\end{figure}

The oxidant reaches the Si front under a LOCOS mask through the pad oxide. The
pad, of thickness $t_\mathrm{p}$, lies between the reacting Si front,
Eq.~(\ref{eq:bcreaction}), and an impermeable mask,
Eq.~(\ref{eq:bczero}). A few pad thicknesses beyond the mask edge, the
concentration in the pad is the lowest mode
\begin{equation}
  C \propto \cos[\beta(t_\mathrm{p} - y)]\,e^{-\beta x}, \qquad
  \beta t_\mathrm{p}\tan(\beta t_\mathrm{p})
  = \frac{k_\mathrm{s} t_\mathrm{p}}{D},
  \label{S-eq:paddecay}
\end{equation}
with the height $y$ above the front and the distance $x$ from the mask edge.
The higher modes decay within $t_\mathrm{p}/\pi$. The decay length
$1/\beta$, close to $\sqrt{D t_\mathrm{p}/k_\mathrm{s}}$ for a thin pad, sets
how far the oxidant, and with it the bird's beak, reaches under the mask. For
the 15\,nm pad of the LOCOS runs of Section~\ref{sec:locos}, with
$D = 0.157\,\upmu$m$^2$/h and $k_\mathrm{s} = 0.74\,\upmu$m/h of wet
oxidation at 1000\,\textdegree C, it is 57.08\,nm. The test runs on grids of
5\,nm, 2.5\,nm, and 1.25\,nm, with the material boundaries on grid lines and
shifted by 0.37 grid cells. The decay of the computed
concentration is fitted along the pad over three decay lengths, starting five
pad thicknesses beyond the mask edge. Every row of grid points in the pad
gives the length of the concentration at the Si front within a relative
$10^{-4}$. This length is 8.89\,\%, 4.35\,\%, and 2.15\,\% short of $1/\beta$
on the 5\,nm, 2.5\,nm, and 1.25\,nm grids with the pad on grid lines, and
2.81\,\%, 1.40\,\%, and 0.70\,\% short with the shifted pad
(Fig.~\ref{S-fig:exact}a). The error halves with the grid spacing, as expected
from the first-order stencils at the boundaries, and the Richardson
extrapolation of the two finer grids gives the exact length within 0.05\,\%.

The nitride bends where the growing oxide lifts its edge, and its bending
stiffness sets how far the lift reaches under the mask. On the same grids, a
nitride strip of thickness $t$ on a narrow oxide post, with gas under its two
arms, is given the pre-stress $\sigma_{xx} = 2s_1\zeta/t$. This pre-stress
varies linearly with the distance $\zeta$ from the mid-plane and carries the
bending moment $s_1t^2/6$ without an axial force. Released in one elastic step, each
free arm bends to the uniform curvature of plane-strain beam theory,
\begin{equation}
  w'' = \frac{2s_1}{E't}, \qquad E' = \frac{E}{1 - \nu^2},
  \label{S-eq:bending}
\end{equation}
independently of how the post holds the strip. With $E = 270$\,GPa and
$\nu = 0.27$, the curvature fitted on both arms of a strip 40\,nm thick lies
0.026\,\% to 0.035\,\% below Eq.~(\ref{S-eq:bending}) on the three grids, on
grid lines and shifted. For a strip 140\,nm thick, it lies 0.018\,\%
below on the 2.5\,nm grid (Fig.~\ref{S-fig:exact}b). This error is nearly the
same on all grids and comes from the residual shear modulus of $10^{-6}$ at
the corners of the free surface (Section~\ref{sec:mechsolver}), which
resists a rigid rotation of the surface.

\section{Calibration of the stress laws on the oxidized cylinders}
\label{S-sec:kaofit}

Kao et al.~\cite{Kao1987} etched the cylinders
and holes 3\,$\upmu$m deep into (100) silicon, oxidized them, covered them
with polysilicon, and lapped them down to the middle of their height. There,
they measured the oxide thickness by SEM at the (110) points of the
circumference and normalized it to the oxide on a flat (100) wall. Of the 101
points digitized from their figures, 67 are for wet and 34 for dry
oxidation. Their model neglects the orientation dependence of the
reaction rate, and they argued that regions of faster growth build up more
stress and slow down more, which evens out the growth around the
circumference~\cite{Kao1988}. The runs follow them with $r = 1$ in
Eq.~(\ref{eq:orientation}). This choice is consistent with the flattest
surface in the data, a hole of 173\,$\upmu$m radius oxidized in steam at
1100\,\textdegree C, which gives 0.996. At this temperature, however, the
oxide on a flat (110) wall is 1.05 times as thick as on a (100)
wall~\cite{Kao1987}.

Each 2-D run simulates the cross-section of one cylinder or hole in a square
domain with reflective boundaries and starts from bare silicon with the
start-up of Eq.~(\ref{eq:startup}). The flat thickness $X$ is that given by
Kao et al.~\cite{Kao1987} for wet oxidation, 458\,nm to 555\,nm, and the
nominal 350\,nm for dry oxidation. The initial radius is the target radius
plus, for a cylinder, or minus, for a hole, the silicon thickness $X/\alpha$
that a planar oxide of thickness $X$ consumes. The oxidation time is that in
which a planar (100) oxide grows from the 2\,nm native oxide to $X$, so that
model and experiment share the flat reference. A run gives one point, the
oxide thickness $b - a$ normalized to $X$ at the inverse final radius $1/a$,
where $a$ and $b$ are the mean radii of the Si/SiO$_2$ interface and of the
oxide surface. The four or five runs of a data group span the measured radii
from 0.9 times the smallest to 1.1 times the largest, up to 10\,$\upmu$m, with
one further run of up to 20\,$\upmu$m radius where data lie beyond
10\,$\upmu$m. Three more runs extend the convex groups at 800\,\textdegree C
and 900\,\textdegree C to their smallest cylinders, so that every measured
point lies within the range of the runs. A planar run gives the point at $1/r
= 0$, and the model values at the measured radii are interpolated linearly in
$1/r$ between the runs of a group. Each run uses the coarsest of the grid
spacings 10\,nm, 5\,nm, and 2.5\,nm that places at least 30 cells across the
radius. Refining the grid from 10\,nm to 5\,nm and 2.5\,nm lowers the
normalized thickness of a convex cylinder of 0.3\,$\upmu$m radius in steam at
1000\,\textdegree C by 0.011 and by a further 0.009. On the 10\,nm grid, the
planar runs give 1.002 to 1.010.

The 1-D radial model keeps the oxide in radial equilibrium and free of
traction at its surface. It solves the steady radial diffusion with the
boundary conditions of Eq.~(\ref{eq:bcgas}) and
Eq.~(\ref{eq:bcreaction}) and integrates the growth in time with the stress
fed back into the kinetics. The calibration adds to each 1-D value the
difference between the 2-D and 1-D results. This difference depends on the
viscosity and on $V_D$, and it is interpolated from
sets of 2-D runs on coarser grids that span the searched parameter range, one
of them close to the calibrated parameters.

The dry points fix the dry viscosity near 1200\,\textdegree C, where shear
thinning lowers it by at most a factor of 6 in the 1-D model. At
900\,\textdegree C and 1000\,\textdegree C, the dry oxide at the Si interface
flows far above the critical shear stress $2k_\mathrm{B}T/V_\mathrm{c}$, its
viscosity falls by factors of 50 to $4\times10^4$ below $\eta_0$, and its
stress grows only with the logarithm of $\eta_0$. A higher dry viscosity at
these temperatures, through a higher $E_\eta$, therefore describes the data
about as well, and the rms deviation decreases slowly toward higher dry
viscosities without a minimum in the searched range. The dry $\eta_\mathrm{ref}$ is set to the
lowest value that lies within one standard deviation of the optimum. Within
this range, the sum of squared deviations, with $\eta_\mathrm{ref}$ held and the six other
parameters recalibrated, exceeds its minimum by at most the factor $1 + 1/(n - 7)$
for $n = 101$ points and seven parameters. With the dry
$\eta_\mathrm{ref}$ held, the standard errors are the square roots of the
diagonal elements of the covariance matrix
$s^2(\mathbf{J}^\mathsf{T}\mathbf{J})^{-1}$. Here, $\mathbf{J}$ is the
Jacobian of the 101 deviations with respect to $V_k$, the two $V_D$, the wet
$\log_{10}\eta_\mathrm{ref}$, and the two $E_\eta$ at the calibrated values,
and $s^2$ is the sum of the squared deviations divided by $n - 6$. They are
1.1\,\AA$^3$ for $V_k$, 4.5\,\AA$^3$ and 1.1\,\AA$^3$ for the wet and dry
$V_D$, a factor of 1.6 for the wet $\eta_\mathrm{ref}$, and 0.40\,eV and
0.33\,eV for the wet and dry $E_\eta$.
Wet and dry points thus call for different diffusion activation volumes, while
one reaction activation volume serves both oxidants. The smaller dry $V_D$
offsets the higher pressure in the dry oxide. The dry oxide is about 2700
times as viscous as the wet oxide at 1000\,\textdegree C
(Table~\ref{tab:params}). In holes of 1\,$\upmu$m radius in the 1-D model,
however, the shear thinning of Eq.~(\ref{eq:eyring}) leaves it with only 1.7
and 2.0 times the interface pressure of the wet oxide at 900\,\textdegree C and
1000\,\textdegree C. The ratio of 1.65 between the wet and dry activation
volumes largely compensates this higher pressure. At 1100\,\textdegree C and
1200\,\textdegree C, the ratio of the pressures rises to 2.8 and 4.7, while the
wet oxide carries at most 0.33\,GPa.

Calibrated with all seven parameters in the 1-D model alone, without the 2-D
differences, the two-sided diffusivity law $D = D_0\,e^{-PV_D/k_\mathrm{B}T}$
gives an rms deviation of 0.060, against 0.052 for the compression-only law
calibrated in the same way. The two laws coincide in the compressed oxide of the
holes and differ on convex cylinders, where the two-sided law raises the
diffusivity in the oxide under tension. The two-sided law describes the wet points
about as well, with 0.043 against 0.047, and the dry points worse, with 0.084
against 0.060. With the parameters of the compression-only calibration, it makes the
oxide on dry convex cylinders 0.13 to 0.32 too thick on average. Its own
calibration ends at a dry $V_D$ of 15\,\AA$^3$, which leaves the oxide in the dry
holes at 1100\,\textdegree C and on dry convex cylinders at 1000\,\textdegree
C and 1100\,\textdegree C too thick by 0.10, 0.09, and 0.05 on average.

Over all 101 points, the rms deviation of the 2-D runs is 0.046, against 0.077
for the 1-D model with the same parameters, and it is 0.056 for wet convex,
0.037 for wet concave, 0.062 for dry convex, and 0.036 for dry concave
surfaces. At the two largest deviations, on convex cylinders in steam, the
model gives 0.69 against measured 0.55 at 0.27\,$\upmu$m radius and
900\,\textdegree C and 0.79 against 0.91 at 1.0\,$\upmu$m radius and
800\,\textdegree C. On concave surfaces, Kao et al.\ measured thicker oxide at
800\,\textdegree C than at 900\,\textdegree C~\cite{Kao1987}, while the
retardation of the model grows monotonically as the temperature falls. The wet
concave groups at 800\,\textdegree C and 900\,\textdegree C therefore lie
0.036 below and 0.028 above the data on average.

\begin{figure}[!htbp]
  \centering
  \includegraphics[width=0.6\textwidth]{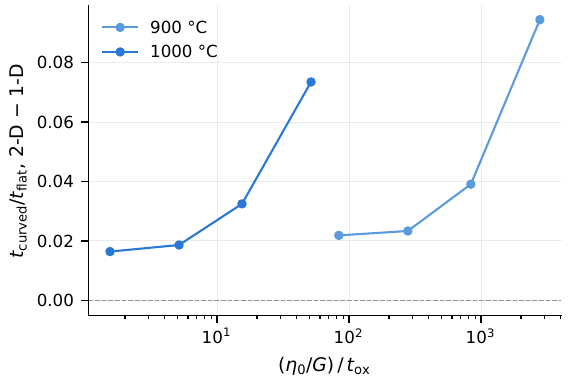}
  \caption{Difference between the normalized oxide thickness of the 2-D model
  and that of the purely viscous 1-D model at the same final radius, against
  the ratio of $\eta_0/G$ to the oxidation time. The two lines are for a dry
  hole at 900\,\textdegree C (Si radius 1.6\,$\upmu$m) and one at
  1000\,\textdegree C (1.9\,$\upmu$m), and the shear modulus rises from right
  to left along them.}
  \label{S-fig:gscan}
\end{figure}

On average, the 2-D runs lie on or above the 1-D model in every group. On
convex surfaces, the mean difference is 0.000 to 0.010 at all temperatures,
comparable to the offset of the planar runs. On concave surfaces, it grows
with the ratio of the low-stress relaxation time $\eta_0/G$ of the oxide
(Section~\ref{sec:oxide}) to the oxidation time. Where this ratio is below
0.1, the mean difference is again 0.006 to 0.017. At the ratios 0.27 and 1.6
of wet oxidation at 1000\,\textdegree C and dry oxidation at
1100\,\textdegree C, it is 0.027 and 0.024. In the four groups where the ratio
lies between 3 and 3000, wet oxidation at 800\,\textdegree C and
900\,\textdegree C and dry oxidation at 900\,\textdegree C and
1000\,\textdegree C, it rises to 0.048 to 0.151.
The relaxation time matters because over oxidation times much shorter than
$\eta_0/G$, a Maxwell oxide deforms elastically, and its stress stays below
that of the purely viscous oxide of the 1-D model. In the dry holes at 900\,\textdegree C and
1000\,\textdegree C, $\eta_0/G$ is $1.9\times10^{5}$\,h and 1000\,h, against
oxidation times of 67\,h and 19.5\,h. There, the 2-D model lies up to 0.25 and
0.14 above the 1-D model and closer to the data, with rms deviations of 0.037
and 0.058 against 0.178 and 0.136. A higher shear modulus moves the Maxwell
oxide toward the viscous limit. Raising it from $3\times10^{10}$\,Pa to
$10^{11}$\,Pa, $3\times10^{11}$\,Pa, and $10^{12}$\,Pa in one hole at each
temperature lowers the difference from the viscous 1-D model from 0.094 to
0.022 at 900\,\textdegree C and from 0.073 to 0.016 at 1000\,\textdegree C
(Fig.~\ref{S-fig:gscan}). Most of the difference therefore comes from the
elasticity of the oxide, and the calibrated dry $V_D$ holds for the shear modulus
of Table~\ref{tab:params}.

\section{Details of the LOCOS runs}
\label{S-sec:runs}

Each LOCOS run of Section~\ref{sec:locos} covers half a pitch, between
mirror planes at the centre of a nitride line and at the centre of the
neighbouring field region, on a 2.5\,nm grid. It starts from the 15\,nm pad
oxide on the whole surface and a nitride line on it, 0.12\,$\upmu$m thick and
1\,$\upmu$m long, and the nitride does not oxidize in the model. The
Si/SiO$_2$ interface was read from the SEM images of Senez
et al.~\cite{Senez2000} at 18 points and 19 points between the line centre
and the field centre (Fig.~\ref{fig:locos}), and the computed interface is compared with these
points on the axes of the images without any shift.

The film in the SEM image of Fig.~\ref{fig:drob}b was grown with 60 ALD
cycles, and the profiles of the image were traced by hand on the original file, with the
vertical scale corrected for the tilt of the stage. The run of
Section~\ref{sec:drob} uses a 0.6\,nm grid, coarsened once to 1.2\,nm
after 0.13\,h, and starts with the film on a native oxide of 1.8\,nm, the
value Drob et al.\ assumed. It uses $B = 0.0118\,\upmu$m$^2$/h and
$B/A = 0.159\,\upmu$m/h, so that $D/k_\mathrm{s} = A/2 = 37$\,nm, and the
permeability ratio $\gamma = 109$ of the film (Section~\ref{S-app:dealgrove}).
Under the film, the normalized excess thickness $e$ of the run decays over
$48.4 \pm 1.0$\,nm and that of the image over $30.9 \pm 1.0$\,nm, from
exponential fits for $0.05 < e < 0.6$. The computed $e$ falls to 0.1 under
the film at 75\,nm from the point where $e = 0.5$, against 45\,nm in the
image.

In the corner run of Section~\ref{sec:corner}, the nitride covers one
quarter of the domain, with the corner of the island at its centre, and the
windows between the islands are 0.5\,$\upmu$m wide. The number of grid points
in the oxide grows from 38\,000 to 233\,000 during the run. After 0.25\,h, the
oxide 0.1\,$\upmu$m inside the edges is 66\,nm thick on the diagonal and
47\,nm at the straight edge. Between 10\,nm and 50\,nm inside the edges, the
lower surface of the nitride slopes by 11\textdegree{} at the straight edge
and along the diagonal, and the volume of the nitride stays within 1\,\% of
its initial value. Within 25\,nm of a straight edge and more than
0.1\,$\upmu$m from the corner, the 99th percentile of the pressure falls from
1.7\,GPa at 0.05\,h to 0.5\,GPa at 0.25\,h.

\section{Comparisons between runs}
\label{S-sec:comparisons}

The 3-D implementation is compared with the 2-D one on the structure of
Section~\ref{sec:drob} with stress-independent kinetics. The 3-D run
covers the cell of the 2-D run in a slab that extends 12\,nm in the third
direction, with mirror planes at both of its ends. It takes the same number
of time steps as the 2-D run with the same inputs, 168, whose sizes differ
by at most 1.5\,\%, and it coarsens the grid at the same time. Its
interfaces, oxide pressure, and film stress are compared with those of the
2-D run at every output from 0.25\,h to 3\,h (Table~\ref{S-tab:verification}),
and they do not vary through the slab.

With the fixed step bound and with the adaptive step, the runs with the
Al$_2$O$_3$ mask in Section~\ref{sec:adaptive} give 159.0\,nm and 159.1\,nm of open oxide without the
thin-regime term and 163.2\,nm and 163.4\,nm with it. The decay lengths
under the film are $63.2 \pm 1.0$\,nm and $63.1 \pm 1.0$\,nm without this
term and $65.9 \pm 1.0$\,nm and $65.5 \pm 0.9$\,nm with it.

In the GPU benchmark of Section~\ref{sec:benchmark}, the pressure at a grid
point differs between the GPU and the CPU runs by at most 850\,Pa, 4.9\,kPa,
and 0.11\,MPa on the 5\,nm, 3.125\,nm, and 2.5\,nm grids. The peak pressures
of these runs are 1.8\,GPa to 2.2\,GPa. The CPU run on the 5\,nm grid gives
the same result bit for bit on the PC and on the cluster node. Both 5\,nm runs
were repeated at the end of their series. The repeated CPU run gives the same
result bit for bit, and the repeated GPU run agrees within 4\,Pa in the
pressure. The wall times of the repeated runs differ by 0.15\,\% on the CPU
and by 2\,\% on the GPU.

The grid series of the LOCOS runs in Section~\ref{sec:convergence} refines
the grid from 5\,nm to 2.5\,nm and from 2.5\,nm to 1.25\,nm. These
refinements move the Si interface along the beak down on average by 2.2\,nm and 0.8\,nm after 3.0\,h at
920\,\textdegree C and by 2.3\,nm and 0.9\,nm after 1.25\,h at
1000\,\textdegree C. In the field, the refinement from 2.5\,nm to 1.25\,nm thins
the oxide by 0.5\,nm to 1.6\,nm, at most 0.8\,\%, at every common output, every
0.5\,h and 0.25\,h. The 5\,nm runs end the process with a field oxide
2.9\,nm and 3.2\,nm thicker than the 2.5\,nm runs. At the end of the process,
the rms deviation of the computed Si interface from the measured points
differs by at most 1.0\,nm between the 5\,nm and 2.5\,nm grids. On the
1.25\,nm grid, 45\,\% more oxidant passes the nitride edge than on the 5\,nm
grid, 60\,nm inside the edge in the time step ending at 0.5\,h at
920\,\textdegree C.

In these runs, the
pressure in the layer above the Si front at the start of the beak has a
minimum 15\,nm inside the nitride edge in the time step ending at 0.25\,h at
1000\,\textdegree C. This minimum is 0.66\,GPa, 0.58\,GPa, and 0.67\,GPa on
the 5\,nm, 2.5\,nm, and 1.25\,nm grids, against 1.25\,GPa to 1.47\,GPa next
to the nitride. In the time step ending at 0.5\,h at 920\,\textdegree C, 10\,nm
inside the edge, the minimum is 0.48\,GPa, 0.37\,GPa, and 0.33\,GPa.

The run on the 0.625\,nm grid covers the first 0.5\,h at
1000\,\textdegree C. Along the beak, the three refinements from 5\,nm to
0.625\,nm move the Si interface down by 0.50\,nm, 0.28\,nm, and 0.05\,nm after
0.25\,h and by 1.06\,nm, 0.82\,nm, and 0.07\,nm after 0.5\,h. Refining the
grid from 2.5\,nm to 1.25\,nm and from 1.25\,nm to 0.625\,nm raises the
lateral oxidant flux 60\,nm inside the edge by 12\,\% and 14\,\% in the time
step ending at 0.25\,h. In the time step ending at 0.5\,h, it raises this flux
by 25\,\% and 2\,\%. In the last refinement, the pressure minimum averaged over the columns 5\,nm to 40\,nm inside the edge
changes by 0.06\,GPa and 0.02\,GPa. The field oxide is 145.2\,nm, 143.3\,nm,
142.2\,nm, and 141.5\,nm thick on the four grids after 0.25\,h and 230.1\,nm,
228.0\,nm, 226.9\,nm, and 226.1\,nm after 0.5\,h. Each refinement thus thins
it by 0.7\,nm to 2.1\,nm, or 0.3\,\% to 1.3\,\%. The pressure factor of the
diffusivity in Eq.~(\ref{eq:dlaw}), averaged over the field oxide, falls
from 0.738 on the 5\,nm grid to 0.696 on the 0.625\,nm grid in the time step
ending at 0.25\,h.

\end{document}